%% file: main.tex
\documentclass[10pt,aps,pra,twocolumn,longbibliography,amsmath,amssymb,floatfix,superscriptaddress]{revtex4-2}

\usepackage{mathtools}
\usepackage{physics}
\usepackage{bm}
\usepackage{graphicx}
\graphicspath{{figures/}}
\usepackage{placeins}

\usepackage{booktabs}
\usepackage{xcolor}
\usepackage{hyperref}
\hypersetup{
  colorlinks=true,
  linkcolor=blue!70!black,
  citecolor=green!50!black,
  urlcolor=blue!70!black,
}

\input{macros.tex}
\input{numerics.tex}
\input{numerics_state_preparation.tex}

\begin{document}

\title{Quantum simulation of the \texorpdfstring{$\Z_3$}{Z3} chiral clock model\texorpdfstring{\\}{ }with globally driven Rydberg atom arrays}

\author{Denis V.\ Kurlov}
\author{Anatoliy I.\ Lotkov}
\author{Valerii K.\ Kozin}
\affiliation{Department of Physics, University of Basel, Klingelbergstrasse 82, 4056 Basel, Switzerland}
\author{Chayma Bouazza}
\affiliation{Saudi Aramco, Dhahran, Saudi Arabia}
\author{Jelena Klinovaja}
\affiliation{Department of Physics, University of Basel, Klingelbergstrasse 82, 4056 Basel, Switzerland}
\author{Daniel Loss}
\affiliation{Department of Physics, University of Basel, Klingelbergstrasse 82, 4056 Basel, Switzerland}
\affiliation{Physics Department, King Fahd University of Petroleum and Minerals, 31261, Dhahran, Saudi Arabia}
\affiliation{Quantum Center, KFUPM, Dhahran, Saudi Arabia}
\affiliation{RDIA Chair in Quantum Computing}
\date{\today}

\begin{abstract}

The $\Z_3$ chiral clock model is the minimal lattice model that hosts
parafermion edge modes, the interacting $\Z_n$ generalization
of Majorana modes. We show how a globally driven
Rydberg atom array realizes this model in its low-energy sector. A logical qutrit is encoded in the single-excitation manifold of a
triangular three-atom cell. The global Rabi drive generates the
transverse field and a common rotation of the unit cells makes the effective qutrit-qutrit interaction chiral. The $\Z_3$ symmetry
broken by the bond geometry is restored by two Rabi-dressed ancilla
atoms per bond, whose adiabatic response cancels the two-body
$\Z_3$-breaking terms, and by per-vertex detuning offsets that absorb the one-body
$\Z_3$-breaking remainder. We use a realistic parameter regime achievable in
present-day experiments. The exact diagonalization of the full
microscopic Rydberg Hamiltonian demonstrates excellent agreement between its low-energy spectrum and the full spectrum of the chiral clock model. In noiseless simulations, a global anneal prepares the
low-energy ordered manifold.
Time-programmable per-atom detunings prepare clock configurations
whose subsequent quench dynamics closely follow the target model. Both
demonstrated preparation protocols exceed the platform's quoted total
programmed-duration limit.

\end{abstract}

\maketitle

\input{sections/01_introduction.tex}
\input{sections/02_chiral_clock_model.tex}
\input{sections/03_rydberg_implementation.tex}

\input{sections/04_symmetry_elimination.tex}

\input{sections/05_effective_hamiltonian.tex}
\input{sections/06_state_preparation.tex}
\input{sections/07_conclusions.tex}

\begin{acknowledgments}
This work was supported as a part of NCCR SPIN, a National Centre of Competence in Research, funded by the Swiss National Science Foundation (grant number 225153). This work has received funding from the Swiss State Secretariat for Education, Research and Innovation (SERI) under contract number M822.00078. 
D.L. acknowledges the Deanship of Research and the Quantum Center at KFUPM for the support received under Grant no. CUP25102 and no. INQC2600, respectively.

\end{acknowledgments}

\paragraph*{Data and code availability.}
The data and code supporting the results of this study are available
from the authors upon request.

\input{appendices.tex}

\FloatBarrier

\bibliography{references}

\end{document}

%% file: macros.tex
\newcommand{\om}{\omega}
\newcommand{\Cvi}{C_6}
\newcommand{\Z}{\mathbb{Z}}
\newcommand{\Utri}{U_{\triangle}}
\newcommand{\Dtri}{\Delta_{\rm cell}}
\newcommand{\Dglob}{\Delta_{\rm glob}}
\newcommand{\Dloc}{\Delta_{\rm loc}}
\newcommand{\chiF}{\chi_{\rm F}}
\newcommand{\fc}{f_{\rm c}}

\newcommand{\kHz}{\,\mathrm{kHz}}
\newcommand{\MHz}{\,\mathrm{MHz}}
\newcommand{\GHz}{\,\mathrm{GHz}}
\newcommand{\um}{\,\mu\mathrm{m}}
\newcommand{\us}{\,\mu\mathrm{s}}

\newcommand{\hc}{\mathrm{h.c.}}

%% file: numerics.tex
\newcommand{\CSix}{862.69}    
\newcommand{\Omegaval}{1.18}  

\newcommand{\aval}{4.55}               
\newcommand{\Utrival}{97.23}           
\newcommand{\Dcellval}{19.50}          
\newcommand{\fpertval}{22.33}          
\newcommand{\fPertAgreementPct}{0.32}  
\newcommand{\GammaCellVal}{19.50}      

\newcommand{\Rval}{14.9}              
\newcommand{\alphaval}{66}            
\newcommand{\etaval}{0.18}            
\newcommand{\hOneTwoMagVal}{33.87}    
\newcommand{\hOneTwoArgVal}{-158.64}  
\newcommand{\hOneOneMagVal}{39.83}    
\newcommand{\hOneZeroMagVal}{54.12}   
\newcommand{\hZeroOneMagVal}{88.95}   

\newcommand{\VABval}{113.3}              
\newcommand{\hOneOneAncMagVal}{40.85}    
\newcommand{\hOneOneTotMagVal}{1.08}     
\newcommand{\hOneTwoTotMagVal}{32.78}    
\newcommand{\hOneTwoTotArgVal}{-154.98}  
\newcommand{\hOneOneSuppress}{0.027}     
\newcommand{\hOneOnePhaseOffset}{0.5}    
\newcommand{\hOneOneMagMismatch}{2.6}    
\newcommand{\hOneTwoPreserve}{96.8}      
\newcommand{\cThreeBreakPct}{1.7}        
\newcommand{\delDeltaJzero}{20}          
\newcommand{\delDeltaJone}{-230}         
\newcommand{\delDeltaJtwo}{210}          
\newcommand{\delDeltaJpzero}{-120}       
\newcommand{\delDeltaJpone}{340}         
\newcommand{\delDeltaJptwo}{-220}        
\newcommand{\delDeltaMax}{340}           
\newcommand{\ancAxVal}{6.95}             
\newcommand{\ancAyVal}{-7.65}            
\newcommand{\ancAdetVal}{0.0}            
\newcommand{\ancBxVal}{8.40}             
\newcommand{\ancByVal}{6.30}             
\newcommand{\ancBdetVal}{0.0}            

\newcommand{\Jval}{32.78}                  
\newcommand{\phival}{25.02}                
\newcommand{\fval}{22.33}                  
\newcommand{\Gval}{31.67}                  
\newcommand{\fOverGval}{0.705}             
\newcommand{\hOneOneSingleBondPct}{3.3}    
\newcommand{\hOneOneChainPct}{1.4}         
\newcommand{\delDeltaChainZero}{-98}       
\newcommand{\delDeltaChainOne}{108}        
\newcommand{\delDeltaChainTwo}{-10}        
\newcommand{\delDeltaNaiveZero}{-100}      
\newcommand{\delDeltaNaiveOne}{110}        
\newcommand{\delDeltaNaiveTwo}{-10}        
\newcommand{\delDeltaCorrMax}{2.0}         
\newcommand{\delDeltaUniFirstZero}{23}     
\newcommand{\delDeltaUniFirstOne}{-233}    
\newcommand{\delDeltaUniFirstTwo}{210}     
\newcommand{\delDeltaUniLastZero}{-123}    
\newcommand{\delDeltaUniLastOne}{343}      
\newcommand{\delDeltaUniLastTwo}{-220}     
\newcommand{\delDeltaUniDevMax}{0.8}       
\newcommand{\boundaryLIndepMaxVal}{0.012}  
\newcommand{\adjCellDevMaxVal}{0.75}       

\newcommand{\xiTopo}{2.95}  

\newcommand{\rabiMaxVal}{2.51}       
\newcommand{\detMaxVal}{19.9}        
\newcommand{\localDetMaxVal}{19.89}  
\newcommand{\minSpacingVal}{4.0}     
\newcommand{\posSysVal}{0.05}        
\newcommand{\maxEvolTimeVal}{4.0}    

\newcommand{\agreementMaxVal}{9.5}        
\newcommand{\logicalWeightMinVal}{0.987}  
\newcommand{\edgeGapMicroLsix}{7.5}       
\newcommand{\edgeGapCCMLsix}{7.7}         
\newcommand{\edgeGapNaiveLsix}{15.5}      
\newcommand{\edgeUniDevEffMax}{0.3}       
\newcommand{\edgeUniDevMicroMax}{0.3}     
\newcommand{\nLevelsVal}{16}              
\newcommand{\nLevelsLsixVal}{8}           

\newcommand{\fcFidOverG}{0.872 \pm 0.004}       
\newcommand{\fcFidOverJ}{0.843 \pm 0.004}       
\newcommand{\nuFid}{0.746 \pm 0.004}            
\newcommand{\twoOverNuFid}{2.68}      
\newcommand{\nuFidPeak}{0.748}        
\newcommand{\twoOverNuFidPeak}{2.67}  
\newcommand{\fcFidPeakOverG}{0.871}   
\newcommand{\fcFidPhaseOverG}{0.872}  
\newcommand{\phaseMapL}{12}           
\newcommand{\LminFid}{6}              
\newcommand{\LmaxFid}{12}             
\newcommand{\LmaxPbcFid}{18}          
\newcommand{\LminFidFit}{9}           
\newcommand{\fOpFidOverJ}{0.681}      
\newcommand{\fTrivFidOverJ}{1.004}    
\newcommand{\fTrivFidOverG}{1.039}    
\newcommand{\chiFmaxLmaxPbc}{71.9}    
\newcommand{\fDeepTrivOverG}{1.300}   
\newcommand{\mTwoOpPbcLmax}{0.85}     
\newcommand{\mTwoOpPbcLmaxPbc}{0.85}  
\newcommand{\mTwoOpPbcLmin}{0.85}     
\newcommand{\mTwoOpObcLmax}{0.68}     
\newcommand{\mTwoOpObcLmin}{0.60}     

\newcommand{\fcObcBinderCrossSmall}{0.795}  
\newcommand{\fcObcBinderCrossLarge}{0.832}  
\newcommand{\fcObcBinderExtrap}{0.877}      
\newcommand{\fcObcBinderExtrapLin}{0.898}   
\newcommand{\fcObcBinderSigma}{0.004}       
\newcommand{\binderObcSlope}{-0.72}         
\newcommand{\fcObcMtwoCrossSmall}{0.746}    
\newcommand{\fcObcMtwoCrossLarge}{0.800}    
\newcommand{\fcObcMtwoExtrap}{0.866}        
\newcommand{\mTwoObcSlope}{-1.04}           
\newcommand{\fcObcChiFPeakSmall}{0.620}     
\newcommand{\fcObcChiFPeakLarge}{0.760}     
\newcommand{\fcObcChiFExtrap}{0.850}        
\newcommand{\fcPbcBinderExtrap}{0.876}      
\newcommand{\fcPbcBinderGap}{0.004}         
\newcommand{\binderDriftPct}{31}            
\newcommand{\obcMapL}{12}                   

\newcommand{\gsRealManifoldLtwo}{1.000}    
\newcommand{\gsRealManifoldLthree}{0.996}  
\newcommand{\gsRealTon}{50}                
\newcommand{\gsRealTsweep}{200}            
\newcommand{\gsRealTotal}{250}             
\newcommand{\gsRealDmax}{19.9}             

\newcommand{\qTauPi}{0.42}              
\newcommand{\qTrel}{0.25}               
\newcommand{\qTdressStar}{4}            
\newcommand{\qPrepTotal}{4.7}           
\newcommand{\qPrepOverJ}{0.15}          
\newcommand{\qFprepLtwo}{0.987}         
\newcommand{\qFprepLthree}{0.983}       
\newcommand{\qTstarLtwo}{13.8}          
\newcommand{\qTstarLthree}{17.6}        
\newcommand{\gsRealGapSweepMinLtwo}{5.2}    
\newcommand{\gsRealGapSweepMinLthree}{6.6}  

%% file: numerics_state_preparation.tex
\renewcommand{\gsRealGapSweepMinLtwo}{4.41}
\renewcommand{\gsRealGapSweepMinLthree}{6.45}

\newcommand{\qAuditRapidDress}{0.05}


%% file: sections/01_introduction.tex
\section{Introduction}
\label{sec:intro}

Parafermions are the $\Z_n$ generalizations of Majorana zero
modes~\cite{Fradkin1980,Fendley2012,Alicea2016,Hutter2016}.
They retain the appealing
features of Majorana modes, namely the nonlocal storage of quantum
information in edge modes and non-Abelian exchange statistics, while
adding a richer fusion structure that supports braiding operations
Majoranas cannot provide~\cite{Alicea2016}. The price of that richer
structure is interaction: the Majorana chain is a free-fermion
problem~\cite{Kitaev2001}, but no quadratic Hamiltonian hosts
parafermions, and the leading condensed-matter blueprints stack
superconducting proximity on strongly correlated fractional quantum
Hall edges~\cite{Alicea2016} (with a proposed ultracold-bosonic analog
in which a Bose--Einstein condensate replaces the
superconductor~\cite{Maghrebi2015}). This is a demanding combination,
given that even the simpler Majorana program in proximitized nanowires
still lacks a definitive demonstration of its non-Abelian
signatures~\cite{Lutchyn2018}. A number of quantum-simulation approaches have explored
aspects of $\Z_3$ clock and parafermion physics.  A photonic experiment
encoded the ground state manifold of a $\Z_3$ parafermion chain and simulated
its braiding dynamics~\cite{Liu2021}.  More direct
Hamiltonian-engineering proposals include a Josephson-junction array
whose low-energy description maps onto the $\Z_3$ clock
model~\cite{Wauters2025}, as well as a qutrit-native digital
decomposition of the Potts model tailored to trapped-ion
hardware~\cite{Gavreev2026}.  Most recently, a Floquet-driven chiral clock
model has been realized experimentally in a chain of superconducting
qutrits~\cite{Goss2026}.
Quantum simulation of a closely related one-dimensional $\Z_3$ Potts model has been considered in a recent circuit-QED proposal~\cite{Lotkov2026,LotkovZ3Rabi}.
Rydberg-atom platforms provide a somewhat
different route: constrained Rydberg arrays have accessed the critical
behavior associated with the chiral clock model~\cite{Keesling2019},
while Ref.~\cite{Benhemou2023} proposed simulating the braiding and
edge-mode interaction dynamics of the $\Z_3$ topological subspace
using atomic internal levels.  Here we pursue the
complementary goal of engineering the many-body parafermion chain
itself and diagnosing its edge modes directly from the spectrum, with
the realization benchmarked against the specified target Hamiltonian (the $\Z_3$ chiral clock model).

We consider the $\Z_3$ chiral clock model (CCM)
[Eq.~\eqref{eq:ccm}]: a chain of three-state clock variables (qutrits), the
$\Z_3$ generalization of the transverse-field Ising chain, whose
nearest-neighbor interaction carries a chiral phase $\phi$. The model has
a long history in statistical mechanics as a description of
commensurate--incommensurate
transitions~\cite{Ostlund1981,Huse1981,Howes1983}. The quantum chain at
a sufficiently small chiral angle undergoes a direct transition between an ordered
and a disordered phase in a chiral universality
class~\cite{Samajdar2018,Whitsitt2018}, while at larger chiral angles
incommensurate floating phases
intervene~\cite{Howes1983,Zhuang2015,Chepiga2019}.

The ordered phase of the open-boundary $\Z_3$ chiral clock model
(Sec.~\ref{sec:ccm}) is of interest because it hosts localized parafermion edge states, the $\Z_3$ generalization of the Majorana zero modes of
the transverse-field Ising/Kitaev chain~\cite{Fendley2012,Alicea2016}.
Reproducing
these edge modes, together with the exponential collapse of the associated
ground-state splitting, is the target of the quantum simulator constructed in this paper. Importantly for the design, and unlike their
Majorana counterparts, the $\Z_3$ parafermion edge zero modes are not a
generic consequence of the order: they exist only when the coupling is chiral.

It is essential to distinguish two notions of edge zero
mode~\cite{Alicea2016,Jermyn2014}. A \emph{weak} zero mode is a localized operator $\Psi$
that commutes with the Hamiltonian only within the (nearly) degenerate
ground-state manifold, $P_0\,[H,\Psi]\,P_0\simeq0$; it encodes the ground-state
degeneracy but constrains nothing about the rest of the spectrum. A \emph{strong}
zero mode is an operator $\Psi$ that commutes with the full Hamiltonian up
to corrections exponentially small in $L$, carries one unit of $\Z_3$ charge (mapping each eigenstate to its partner in a neighboring charge sector), and is
exponentially localized at an edge; it therefore pairs the entire spectrum
into $\Z_3$ triplets and is robust against symmetry-preserving perturbations. Any
spontaneously ordered phase already possesses a weak zero mode: the local order
parameter (the edge operator $\chi_1=Z_1$, or indeed any $Z_j$) cycles the three
symmetry-broken vacua within the ground manifold, so the weak mode is merely a
restatement of spontaneous symmetry breaking. Only a strong zero mode is a
genuine, protected parafermion edge mode. In the $\Z_3$ CCM, the zero modes are strong only when the interactions are chiral~\cite{Jermyn2014, KempLong2017}.
Chirality is thus a
prerequisite for simulating the topological edge physics. Obtaining a sizable chiral phase $\phi\neq0$ from a
globally driven Rydberg atom array is correspondingly a central constraint on the
microscopic design developed in
Secs.~\ref{sec:implementation}--\ref{sec:effective_ccm}.

Neutral atoms in optical-tweezer arrays, driven coherently to Rydberg
states, are a natural host for such Hamiltonian engineering: atom
positions are programmable, one global laser drives every atom,
site-resolved detunings shape the energy landscape, and system sizes
in the hundreds of atoms are
routine~\cite{Bernien2017,Browaeys2020,Ebadi2021,Scholl2021}. The
chiral clock model has already received considerable attention on this
platform. A detuned Rydberg chain in the blockade regime develops
$\Z_3$-ordered density-wave phases whose melting is governed by chiral clock criticality~\cite{Fendley2004,Samajdar2018,Whitsitt2018}, probed
experimentally through the quantum Kibble--Zurek mechanism~\cite{Keesling2019}. However, that setup does not realize the effective $\Z_3$ CCM Hamiltonian itself, only its universality class. Simulating the former requires building the clock
chain microscopically and realizing a $\Z_3$-symmetric chiral coupling.

In this work we construct such a realization and validate it against
the full microscopic problem. A logical qutrit is encoded in the
single-excitation manifold of a triangular cell of three Rydberg
atoms. The global Rabi drive generates the transverse field through virtual transitions out of that manifold. Finally, the chiral coupling
is achieved geometrically: the atoms belonging to the neighboring cells interact via the van
der Waals interaction. Rotating every triangular cell by a common angle about its
center makes the $\Z_3$-symmetric part of that interaction chiral. The remaining challenge is to make the intercell interaction $\Z_3$-symmetric. This is achieved by placing two Rabi-dressed ancilla atoms per
bond, which adiabatically follow the qutrits in the
Born--Oppenheimer sense.
The ancillas mediate an effective state-dependent interaction between the atoms in neighboring cells.
The detuning of the ancillas is chosen so that this effective interaction cancels with the $\Z_3$-symmetry breaking components of the direct inter-cell interactions. 

We perform a large-scale numerical optimization of the microscopic atomic parameters and obtain a regime in which the Rydberg atom simulator realizes the effective $\Z_3$ CCM in its low-energy supspace. The obtained optimal parameters are realistic for the present-day neutral-atom experiments and satisfy the hardware constrains of Aquila neutral-atom quantum computer~\cite{Wurtz2023}. Specifically, the optimal point corresponds to the value of the chiral coupling $J \simeq \Jval\kHz$, the chiral phase $\phi \simeq \phival^\circ$, and the transverse filed $f \simeq \fval\kHz$. The operating point sits well inside the ordered phase, whose boundary we locate independently by a finite-size fidelity-susceptibility
analysis (Appendix~\ref{app:fidelity_susceptibility}).

The
construction is tested against exact diagonalization (ED) of the complete
microscopic Hamiltonian, which includes the $1/r^6$ van der Waals interactions between all atoms, for systems of
up to $28$ two-level atoms (corresponding up to six logical qutrits). The low-energy
spectrum of the microscopic Hamiltonian matches that of $\Z_3$ CCM to a good accuracy.
The nearly-degenerate ground state manifold exhibits clear exponential decay of the splitting with the system size. This is a a spectral signature of the parafermion edge modes, which is reproduced quantitatively once the inter-bond cross-talk is compensated by a static recalibration of the same per-vertex detunings, universal
across chain lengths.

The paper is organized as follows. Section~\ref{sec:ccm} defines the
model and introduces the facts that are needed for our purposes. Specifically, it discusses the parafermion
representation, the magnetization order parameter, and
the phase diagram of the $\Z_3$ CCM. Section~\ref{sec:implementation} introduces the microscopic Rydberg Hamiltonian, constructs the qutrit encoding and
the transverse field, and analyzes the direct inter-cell interaction,
separating the chirality generated by rotation from the $\Z_3$
breaking generated by the bond axis.
Section~\ref{sec:symmetry_elimination} develops the ancilla
construction that cancels the two-body $\Z_3$ breaking and the
per-vertex detuning offsets that absorb the one-body terms.
Section~\ref{sec:effective_ccm} fixes the operating point and
validates the assembled chain by exact diagonalization, including the
edge-gap collapse. 
Section~\ref{sec:realization} presents preparation and readout protocols.
In Section~\ref{sec:conclusions} we conclude our findings. The number of technical appendices collect the
analytics of the direct interaction
(Appendix~\ref{app:direct_analytics}), the finite-size determination
of the phase boundary (Appendix~\ref{app:fidelity_susceptibility}),
and the operating-point optimization
(Appendix~\ref{app:operating_point}).

%% file: sections/02_chiral_clock_model.tex
\section{The \texorpdfstring{$\Z_3$}{Z3} chiral clock model}
\label{sec:ccm}

The Hamiltonian of the open-boundary $\Z_3$ chiral clock model
(CCM)~\cite{Ostlund1981,Huse1981} for $L$ sites is given by
\begin{equation}
\begin{split}
  H_{\rm CCM} ={}& -J \sum_{j=1}^{L-1}
    \left(e^{i\phi}\, Z_j Z_{j+1}^\dagger + e^{-i\phi}\, Z_j^\dagger Z_{j+1}\right) \\
  &- f \sum_{j=1}^{L} \left(X_j + X_j^\dagger\right),
\end{split}
  \label{eq:ccm}
\end{equation}
where $Z\ket{m} = \om^m \ket{m}$, $X\ket{m} = \ket{m{+}1\bmod 3}$, and
$\om = e^{2\pi i/3}$ is a principal cube root of unity. The coupling constant $J > 0$ sets the interaction scale, $f$
is the transverse field, and the chiral phase $\phi$ breaks the
$Z \leftrightarrow Z^\dagger$ symmetry of the ordinary three-state Potts
chain while preserving the global $\Z_3$ symmetry generated by
$Q = \prod_j X_j$.

The model~\eqref{eq:ccm} undergoes a direct ordered--disordered transition at sufficiently
small chiral angle~\cite{Zhuang2015,Samajdar2018,Whitsitt2018}
(Fig.~\ref{fig:m2_phase_diagram}), the regime
containing our operating point $\phi \simeq \phival^\circ$, while
at larger angles incommensurate floating phases
intervene~\cite{Howes1983,Zhuang2015,Chepiga2019,Nyckees2021}. In the model's higher-dimensional
classical realizations, the commensurate ordered phases form a hierarchy of phases with distinct ordering periods~\cite{Huse1981}. The ordered phase is the parafermion regime of interest
(Sec.~\ref{sec:ccm_parafermions}): with open boundaries, the
three lowest-energy states become exponentially close in energy
with increasing chain length and are separated from the bulk by a gap of
order~$J$. In the disordered phase the lowest triplet remains
split by a gap of order~$J$ for all $L$, and the phase is
adiabatically connected to the trivial product state favored by
the transverse field.

\subsection{Parafermion form}
\label{sec:ccm_parafermions}

\begin{figure*}[!t]
\centering
\includegraphics[width=\textwidth]{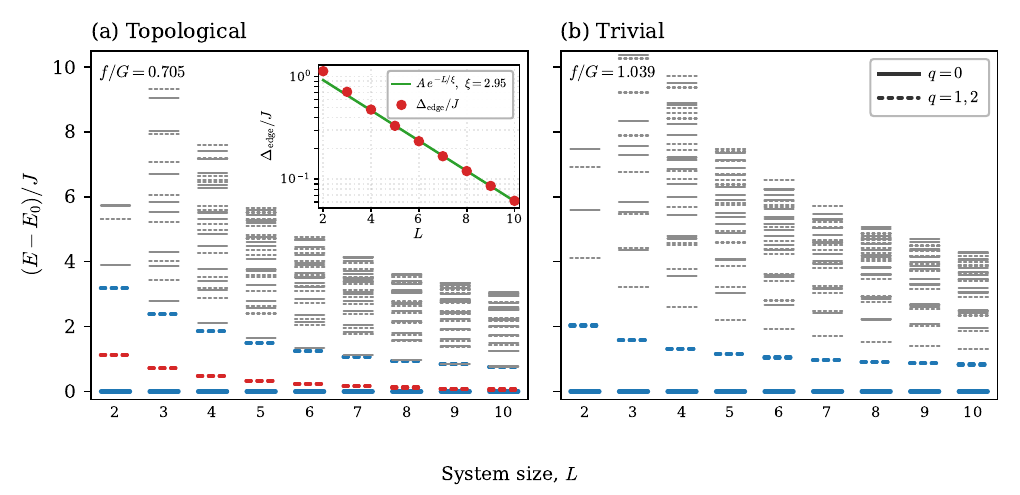}
\caption{%
Lowest energy levels for the open-boundary CCM Hamiltonian~\eqref{eq:ccm} for chain lengths $L = 2, \ldots, 10$ at
fixed $J$ and $\phi \simeq \phival^\circ$, shown for two values of $f/G$.
(a)~Topological operating point of the Rydberg atom simulator,
$f/G \simeq \fOverGval$, in the ordered phase. (b)~Trivial
detuned reference point, $f/G = \fTrivFidOverG$, the reflection of the
operating point through the bulk critical field $\fc/G \simeq \fcFidOverG$
(Appendix~\ref{app:fidelity_susceptibility}), equidistant from the
transition on the disordered side. Energies are shown shifted by the ground-state value
$E_0$ at each $L$, and levels are labeled $E_q^{(n)}$ by $\Z_3$ charge
sector $q \in \{0, 1, 2\}$ and the within-sector index $n = 0, 1, \ldots$
ordered by energy ($n = 0$ is the lowest level of sector $q$, so
$E_0 \equiv E_{q=0}^{(0)}$). Throughout, levels of the $q = 0$ sector are
drawn solid and those of the $q = 1, 2$ sectors dotted, so the charge
sector of every level is legible independently of its color. The ground
state $E_{q=0}^{(0)}$ is drawn in blue. In the ordered phase the
charged-sector partners $E_{q=1,2}^{(0)}$
(red), the $n = 0$ levels of the $q = 1, 2$ sectors, sit a distance
$\Delta_{\rm edge}$ above it (the edge gap, collapsing exponentially
toward $(E - E_0)/J = 0$ with increasing $L$), and the bulk band opens a
further gap of order~$J$ above, its bottom $E_{q=1,2}^{(1)}$ in blue.
In the disordered phase there is no subgap level: the partners
$E_{q=1,2}^{(0)}$ are themselves the bulk-band bottom (blue), a gap of
order~$J$ above the ground state. The blue excited line is therefore a
different state in the two panels, $E_{q=1,2}^{(1)}$ ($n = 1$)
in~(a) versus $E_{q=1,2}^{(0)}$ ($n = 0$) in~(b), because in the
ordered phase the $n = 0$ partners are pulled into the gap to form the
red edge level. All higher levels are gray. The $q = 1$ and $q = 2$
levels are exactly degenerate by complex-conjugation symmetry and appear
as a single superimposed dotted line. Inset: the edge gap
$\Delta_{\rm edge} = E_{q=1}^{(0)} - E_{q=0}^{(0)}$ (red points, the
splitting of the red edge level) at the topological
point on semilogarithmic axes, together with the exponential fit
$A e^{-L/\xi}$ on $L \in \{4, \ldots, 10\}$ yielding the parafermion
localization length $\xi \simeq \xiTopo$.}
\label{fig:ccm_spectrum}
\end{figure*}

To see explicitly that the Hamiltonian~\eqref{eq:ccm} 
can host edge states, it is convenient to rewrite it using 
the Fradkin--Kadanoff transformation~\cite{Fradkin1980},
\begin{equation}
  \chi_{2j-1} = \left(\prod_{k=1}^{j-1} X_k\right) Z_j, \quad
  \chi_{2j} = \om\left(\prod_{k=1}^{j} X_k\right) Z_j,
  \label{eq:chi_def}
\end{equation}
which defines $2L$ operators satisfying the $\Z_3$ parafermion algebra
$\chi_k^3 = 1$, $\chi_k^\dagger = \chi_k^2$, and
$\chi_j \chi_k = \om\, \chi_k \chi_j$ for $j < k$. The inverse relations
$X_j = \chi_{2j-1}^\dagger \chi_{2j}$ and
$Z_j Z_{j+1}^\dagger = \chi_{2j} \chi_{2j+1}^\dagger$ recast
Eq.~\eqref{eq:ccm} as
\begin{equation}
\begin{split}
  H_{\rm CCM} ={}& -J \sum_{j=1}^{L-1}
    \left(e^{i\phi}\, \chi_{2j} \chi_{2j+1}^\dagger + \hc\right) \\
  &- f \sum_{j=1}^{L}
    \left(\chi_{2j-1}^\dagger \chi_{2j} + \hc\right).
\end{split}
  \label{eq:ccm_pf}
\end{equation}
This is the $\Z_3$ parafermion analog of the
Su--Schrieffer--Heeger (SSH)/Kitaev-chain
dimerization picture: $f$ couples parafermions within a site, while $J$
couples parafermions across neighboring sites. At $f = 0$ the endpoint
operators $\chi_1$ and $\chi_{2L}$ appear in neither sum, so they commute
exactly with $H_{\rm CCM}$: they are exact edge zero
modes~\cite{Fendley2012,Alicea2016}, and acting with them on the unique
$q=0$ ground state generates the threefold ordered degeneracy in the
other two $\Z_3$ sectors. At finite $f$, Fendley's
construction~\cite{Fendley2012} produces dressed approximate zero modes
whose weight decays exponentially into the bulk with localization length
$\xi$; the resulting lowest triplet then has an edge gap
$\Delta_{\rm edge}(L) \propto e^{-L/\xi}$ that we extract numerically
in Fig.~\ref{fig:ccm_spectrum}.

\subsection{Control parameter and reference points}
\label{sec:ccm_control}

In the chiral model the energy scale governing the edge physics is
not $J$ itself but
\begin{equation}
  G \equiv J\,|\sin 3\phi|,
  \label{eq:G_def}
\end{equation}
which measures the mutual splitting of the three classical bond
energies $\varepsilon_k = -2J\cos(\phi + 2\pi k/3)$, equivalently
the non-degeneracy of the domain-wall energies, and vanishes at the
achiral points $\phi \in \pi\Z/3$. The ratio $f/(2G)$ sets the
small parameter of Fendley's dressed-zero-mode
construction~\cite{Fendley2012}, so we use the dimensionless ratio
$f/G$ as our control parameter throughout. All numerical reference values quoted
below refer to a single operating point, the specific
effective CCM parameters $(J, \phi, f)$ realized by the microscopic
Rydberg design developed in
Secs.~\ref{sec:implementation}--\ref{sec:effective_ccm}. The bulk phase
boundary in the vicinity of the operating angle $\phi \simeq \phival^\circ$ has been
studied numerically~\cite{Samajdar2018,Whitsitt2018}; we revisit it in
Appendix~\ref{app:fidelity_susceptibility} via a finite-size
fidelity-susceptibility scan of the periodic chain, which yields the
critical line $\fc(\phi)$ drawn on the phase diagram below
(Fig.~\ref{fig:m2_phase_diagram}).

Figure~\ref{fig:ccm_spectrum} contrasts the ordered and disordered
regimes at the microscopic operating point. Panel~(a) uses
$f/G \simeq \fOverGval$, inside the ordered phase; panel~(b)
keeps the same $J$ and $\phi$ but raises the transverse field to
$f/G = \fTrivFidOverG$, inside the disordered phase.
Microscopically the trivial reference is reached by lowering the
cell detuning, which raises the transverse field $f$ through
Eq.~\eqref{eq:f_pert}. The exponential fit
$\Delta_{\rm edge} \propto e^{-L/\xi}$ on $L \in \{4, \ldots, 10\}$
at the operating point (inset) yields the parafermion
localization length $\xi \simeq \xiTopo$.

\subsection{Order parameter and phase diagram}
\label{sec:ccm_order_parameter}

The phase structure is read out by the uniform clock magnetization
$M = \sum_j Z_j$. In a fixed $\Z_3$ charge sector its expectation
vanishes at any finite size, because the symmetry $Q$ is unbroken there
and $M$ shifts the charge, so the finite-size diagnostic is the
charge-conserving squared magnetization per site,
\begin{equation}
  m_0^2
    = \frac{\langle M^\dagger M\rangle}{L^2}
    = \frac{1}{L^2}\sum_{i,j}\langle Z_i^\dagger Z_j\rangle ,
  \label{eq:m2_def}
\end{equation}
the uniform clock structure factor (the subscript is the wavevector
$k = 0$ of the magnetization, not a clock index), similar to the
finite-size squared magnetization $\langle m^2\rangle$  for the transverse-field
Ising chain.

While $H_{\rm CCM}$ is local in the parafermions
[Eq.~\eqref{eq:ccm_pf}], the correlator summed in
Eq.~\eqref{eq:m2_def} is not: iterating the inverse relations of
Sec.~\ref{sec:ccm_parafermions} turns the two-point clock correlator
into a contiguous string of bond bilinears,
\begin{equation}
  Z_i^\dagger Z_j
    = \om^{\,j-i} \prod_{k=i}^{j-1} \chi_{2k}^\dagger\, \chi_{2k+1},
  \qquad i < j,
  \label{eq:pf_string}
\end{equation}
the $\Z_3$ analog of the Majorana string
$\sigma^z_i \sigma^z_j \propto \gamma_{2i}\,\gamma_{2i+1} \cdots \gamma_{2j-1}$
that represents the Ising correlator; at the left edge the
identification is immediate, $Z_1 = \chi_1$. Every term of the double
sum in Eq.~\eqref{eq:m2_def} is such a string, so $m_0^2$ is a string
order parameter of the parafermions that is nevertheless assembled
from local clock measurements, the property that later makes it the
natural experimental readout (Sec.~\ref{sec:phase_diagram_readout}).
Long-range clock order diagnoses the same ordered phase whose
open-chain signature is the edge-mode triplet of
Sec.~\ref{sec:ccm_parafermions}. In the
ordered phase $m_0^2$ plateaus at an $L$-independent value; in the
disordered phase the correlations in Eq.~\eqref{eq:m2_def} decay over a
finite length and $m_0^2$ vanishes as $1/L$
(Appendix~\ref{app:fidelity_susceptibility}).

Away from the operating angle the ordered pattern need not be uniform in space,
and the diagnostic generalizes to the clock structure factor at
wavevector $k$,
\begin{equation}
  m_k^2 = \frac{\langle M_k^\dagger M_k\rangle}{L^2},
  \qquad
  M_k = \sum_j e^{-ikj} Z_j ,
  \label{eq:mk_def}
\end{equation}
of which Eq.~\eqref{eq:m2_def} is the $k = 0$ component. On the wedge
$\phi \le 60^\circ$ containing the operating angle the low-field order
is uniform and $m_0^2$ is the order parameter; on the mirrored wedge
$\phi \ge 60^\circ$ it is period-three, the clock value advancing by
one unit per site, so the ordered pattern has no uniform component
(for $L$ divisible by three) and the order appears at $k = 2\pi/3$.
The two wedges are exact gauge images of one another, with
$m_{2\pi/3}^2(120^\circ - \phi) = m_0^2(\phi)$
(Appendix~\ref{app:fidelity_susceptibility}).

\begin{figure}[tb]
\centering
\includegraphics[width=\columnwidth]{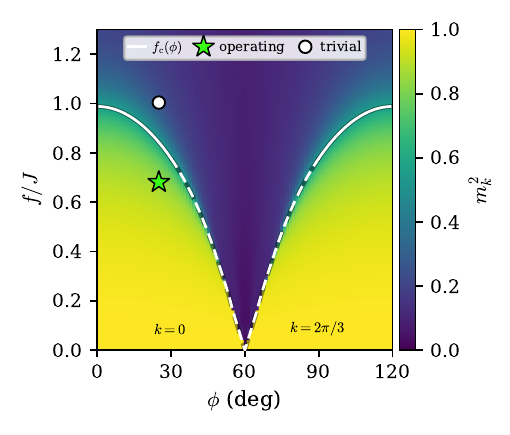}
\caption{%
Phase diagram of the $\Z_3$ chiral clock model~\eqref{eq:ccm} in the
$(\phi, f/J)$ plane, mapped by the squared clock structure factor
$m_k^2$ [Eq.~\eqref{eq:mk_def}] on the
periodic chain ($L = \phaseMapL$, $q = 0$ ground state, linear color
scale), at the commensurate wavevector of each wedge: uniform
$k = 0$ for $\phi \le 60^\circ$, period-three $k = 2\pi/3$ for
$\phi \ge 60^\circ$, the right wedge rendered from the computed
half-domain $\phi \in (0, 60^\circ]$ through the exact gauge identity
$m_{2\pi/3}^2(120^\circ - \phi) = m_0^2(\phi)$
(Appendix~\ref{app:fidelity_susceptibility}). Bright (large $m_k^2$) is
the ordered phase hosting the parafermion edge modes of
Sec.~\ref{sec:ccm_parafermions}; dark is the disordered phase. The
white curve is the critical locus $\fc(\phi)$ determined by the
fidelity-susceptibility ridge of
Appendix~\ref{app:fidelity_susceptibility}: solid over the window where
the numerics find a single, direct chiral
transition~\cite{Zhuang2015,Samajdar2018} ($\phi \le 30^\circ$ and its gauge
mirror $\phi \ge 90^\circ$), dashed at intermediate angles, where the
single ridge is a finite-size crossover estimate. Beyond a Lifshitz
point whose location is model-dependent and not sharply
determined~\cite{Chepiga2019,Nyckees2021}, a narrow incommensurate
(floating) phase intervenes near $\phi = 60^\circ$ in the thermodynamic
limit~\cite{Zhuang2015,Howes1983}, below the resolution
of $L = \phaseMapL$. The green star is the operating point
($\phi = \phival^\circ$, $f/J = \fOpFidOverJ$) realized by the Rydberg
design of Secs.~\ref{sec:implementation}--\ref{sec:effective_ccm},
inside the ordered phase; the white circle is the equidistant trivial
reference ($f/J = \fTrivFidOverJ$), its reflection through the bulk
critical field (Sec.~\ref{sec:ccm_control}).}
\label{fig:m2_phase_diagram}
\end{figure}

Figure~\ref{fig:m2_phase_diagram} maps $m_0^2$ on the periodic chain over
the $(\phi, f/J)$ plane. A bright ordered wedge of large,
$L$-independent $m_0^2$ fills the low-field region on each side of the
achiral point $\phi = 60^\circ$, pinching off there as the chiral scale
$G$ vanishes, and fades across the critical locus $\fc(\phi)$ extracted
from the fidelity-susceptibility ridge of
Appendix~\ref{app:fidelity_susceptibility}; on the mirrored wedge
$\phi \ge 60^\circ$ the plotted observable is the period-three
component $m_{2\pi/3}^2$ of Eq.~\eqref{eq:mk_def}. The operating point sits well inside the ordered
wedge, at $f/G \simeq \fOverGval$ against a bulk critical ratio
$\fc/G \simeq \fcFidOverG$, with the periodic order parameter flat at
$m_0^2 = \mTwoOpPbcLmaxPbc$ across the system sizes of
Appendix~\ref{app:fidelity_susceptibility}; the trivial reference sits
the same distance beyond the locus on the disordered side. The full
finite-size analysis behind the boundary (the scaling collapse and
critical exponent, and the boundary-condition diagnostics) is
collected in Appendix~\ref{app:fidelity_susceptibility}.

%% file: sections/03_rydberg_implementation.tex
\section{Implementation with Rydberg atoms}
\label{sec:implementation}

\begin{figure*}[!tbp]
\centering
\includegraphics[width=\textwidth]{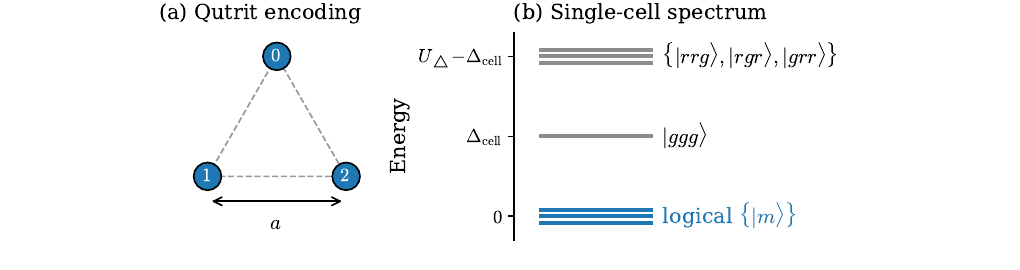}
\caption{%
Qutrit encoding of a single cell and its rotating-frame spectrum.
(a)~Three atoms sit at the vertices of an equilateral triangle with
side length $a$ and share the common large detuning $\Dtri$. The
logical state $\ket{m}$ corresponds to the single excitation
localized on vertex $m$.
(b)~Schematic of the rotating-frame
energies, with the logical manifold highlighted in blue. The single
state $\ket{ggg}$ sits at $\Dtri$ above the logical manifold; the
three doubly excited states $\{\ket{rrg},\ket{rgr},\ket{grr}\}$ sit
at $\Utri - \Dtri$ above the logical manifold (level positions in
the panel are uniformly spaced for clarity, not proportional to
energy). The protection gap that isolates the logical states from
non-logical sectors is therefore $\min(\Dtri, \Utri - \Dtri)$.
}
\label{fig:cell}
\end{figure*}

The goal of this section is to derive an effective $\Z_3$ chiral clock
Hamiltonian of the form~\eqref{eq:ccm} from the microscopic physics of
a globally driven Rydberg array. We first state the microscopic
Hamiltonian (Sec.~\ref{sec:ryd_hamiltonian}), then construct a single
logical qutrit and extract the transverse field
(Sec.~\ref{sec:cell_encoding}), and finally analyze the direct
inter-cell van der Waals (vdW) interaction
(Sec.~\ref{sec:direct_interactions}). The latter already exhibits the
two qualitative features that will reappear throughout the design.
First, a rotation of the triangular cells generates a nonzero chiral
phase ``for free.'' Second, the direct interaction is intrinsically
not $\Z_3$-symmetric (the bond axis breaks the $C_3$ invariance of
an isolated cell), so symmetry-breaking terms appear regardless of
rotation and must be canceled. The cancellation step is the subject
of Sec.~\ref{sec:symmetry_elimination}.

\subsection{Microscopic Hamiltonian}
\label{sec:ryd_hamiltonian}

We consider $^{87}$Rb atoms held in optical tweezers and driven between
the ground state $\ket{g}$ and the Rydberg state
$\ket{r}=\ket{70S_{1/2},m_J=1/2}$ by a single global laser field. The
quantitative values below correspond to representative present-day
neutral-atom hardware, but the construction itself relies only on
ingredients that are standard in current Rydberg-array
experiments: global driving, programmable atom positions, and
site-resolved detunings. In the rotating frame the microscopic
Hamiltonian is
\begin{equation}
  H_{\rm Ryd} ={} -\sum_i \Delta_i \, n_i
  + \frac{\Omega}{2} \sum_i \sigma_i^x 
  + \sum_{i<j} \frac{\Cvi}{r_{ij}^6}\, n_i n_j,
  \label{eq:ryd}
\end{equation}
where $n_i = \ket{r}\!\bra{r}_i$,
$\sigma_i^x = \ket{r}\!\bra{g}_i + \ket{g}\!\bra{r}_i$, $\Delta_i$ is the
local detuning of atom~$i$, $\Omega$ is the global Rabi frequency, and
$r_{ij}$ is the respective inter-atomic distance. For the chosen Rydberg state
$\Cvi=\CSix \GHz\um^6$. Throughout the manuscript we report all
energies and detunings as ordinary frequencies rather than angular
frequencies, so real-time evolution is
$\ket{\psi(t)} = e^{-2\pi i H t} \ket{\psi(0)}$.

Experimentally set inputs (atom positions, detunings, and the global
Rabi frequency) are quoted at realistic control precision:  positions
to $\posSysVal\um$, detunings to $10\kHz$, and the Rabi frequency to
$0.01\MHz$ near the operating point. The position grid matches the
hardware's systematic placement accuracy, $\posSysVal\um$
(Table~\ref{tab:constraints}): nominal coordinates specified more
finely would carry spurious precision. Derived quantities such as $J$, $f$, and $\phi$ are
then extracted from those rounded nominal inputs and may be quoted
more precisely.

\subsection{Qutrit encoding and the transverse field}
\label{sec:cell_encoding}

One qutrit is encoded in a triangular cell of three atoms with side
length $a$, illustrated in Fig.~\ref{fig:cell}(a). The three cell atoms
share a common large detuning $\Dtri$, so within the cell the only
$\Z_3$-breaking input comes from
inter-cell interactions (Sec.~\ref{sec:direct_interactions}); an
isolated driven cell is by construction $C_3$ symmetric. The intra-cell van
der Waals interaction between any pair of vertices is
\begin{equation}
  \Utri = \frac{\Cvi}{a^6},
\end{equation}
which evaluates to $\Utri \simeq \Utrival\MHz$ at the operating
geometry. For $0 < \Dtri < \Utri$ the single-excitation manifold
$\{\ket{rgg},\ket{grg},\ket{ggr}\}$ is separated from both the
zero- and two-excitation sectors by the gap
$\min(\Dtri, \Utri - \Dtri)$. These three single-excitation states
form the logical qutrit states $\ket{m}$, $m = 0, 1, 2$, and the
spatial location of the excitation provides direct position-basis
readout of the qutrit quantum number.

The transverse field is generated by virtual excursions out of the
logical manifold. Starting from $\ket{rgg}$, the global Rabi drive
can either de-excite the occupied vertex to $\ket{ggg}$ at energy
cost $\Dtri$, or excite one of the empty vertices to a doubly
excited state at cost $\Utri - \Dtri$. Returning to the
single-excitation manifold can place the excitation on a different
vertex; in the logical basis this is precisely the cyclic hopping
generated by $X + X^\dagger$.

The crucial symmetry statement is that an isolated triangular
cell is $C_3$ invariant. Within the qutrit manifold the effective
single-cell Hamiltonian must therefore be of the form
\begin{equation}
  H_{\rm cell}^{\rm eff} = E_{\rm cell}\,\mathbf{1}
    - f\,(X + X^\dagger),
  \label{eq:hcell_eff}
\end{equation}
with no additional symmetry-allowed splitting of the three logical
states. ($C_3$ alone would still admit a chiral single-cell term
$\propto i\,(X - X^\dagger)$; it is excluded because the cell
Hamiltonian is real in the logical basis, a time-reversal
symmetry, equivalent here to the mirror symmetry of the isolated
cell, which maps $X \mapsto X^\dagger$.) Higher-order virtual
processes can shift the value of $f$ and the overall energy
$E_{\rm cell}$, but they cannot generate a qualitatively different
qutrit operator as long as the $C_3$ and mirror symmetries of the
cell are preserved.

Because the Rabi drive must leave the logical manifold and return to
it, the leading contribution to $f$ appears at second order in
$\Omega$. The two virtual channels described above add, giving
\begin{equation}
  f = \frac{\Omega^2}{4}
  \left(
    \frac{1}{\Dtri} + \frac{1}{\Utri - \Dtri}
  \right),
  \label{eq:f_pert}
\end{equation}
which yields $f \simeq \fpertval\kHz$ at the rounded nominal
operating point $\Utri \simeq \Utrival\MHz$, $\Dtri = \Dcellval\MHz$.
Exact block-diagonalization of the full eight-state single-cell
Hamiltonian agrees with Eq.~\eqref{eq:f_pert} to within
$\fPertAgreementPct\,\%$ at the operating point.

A central feature of the global-drive design is that $f$ is fixed
entirely by single-cell physics. Once $a$, $\Omega$, and
$\Dtri$ are chosen, the transverse field is independent of the
inter-cell geometry and, as we will see in
Sec.~\ref{sec:symmetry_elimination}, of the ancillas placed near each
bond. (The per-vertex detuning offsets introduced in
Sec.~\ref{sec:symmetry_elimination_onebody} do perturb $f$ at the
sub-percent level via small inter-vertex splittings; this correction
does not enter the operating-point optimization of
Sec.~\ref{sec:effective_ccm} and is instead verified a posteriori at
the operating point, leaving the structural constraint stated here
unaffected.) The bond-engineering problem is therefore
constrained from the outset: one must obtain a sizable chiral
coupling and a small $\Z_3$-breaking residue without treating
$f$ as an additional knob.

\subsection{Direct qutrit--qutrit interaction}
\label{sec:direct_interactions}

\begin{figure}[!htbp]
\centering
\includegraphics[width=\columnwidth]{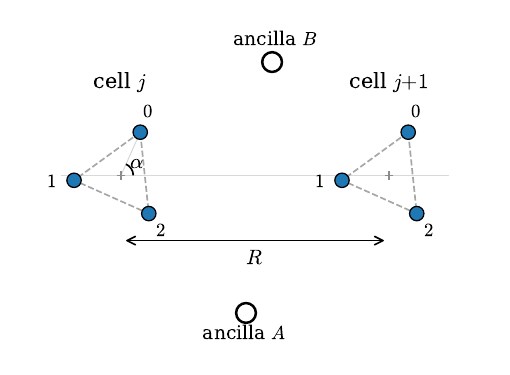}
\caption{%
Two-cell bond geometry between adjacent chain sites $j$ and $j+1$,
together with the two ancilla atoms $A$ (below the bond axis) and
$B$ (above) used in Sec.~\ref{sec:symmetry_elimination} to restore
$\Z_3$ symmetry. The two triangular cells share a common rotation
angle $\alpha$ about their centers, measured from the bond axis to
the radius pointing to vertex $m = 0$. The figure is drawn at the
operating-point geometry $\alpha = \alphaval^{\circ}$,
$R = \Rval\um$, $a = \aval\um$ (Sec.~\ref{sec:effective_ccm}). The ancillas,
shown as open circles, sit at asymmetric positions on either side
of the bond axis with independently tunable detunings
$\Delta_A, \Delta_B$; their role is discussed in
Sec.~\ref{sec:ancilla_construction}.
}
\label{fig:bond}
\end{figure}

We now turn to the interaction between two neighboring qutrit cells,
illustrated in Fig.~\ref{fig:bond}. Place the two cell centers on the
bond axis at separation $R$, and rotate both triangles by the same
angle $\alpha$ about their centers (measured from $+\hat{x}$ to the
radius pointing toward vertex $m = 0$, so $\alpha = 0$ is the aligned
configuration with vertex $0$ of each cell on the bond axis). Within
the logical product basis the bond Hamiltonian induced by the bare
van der Waals interaction is then
\begin{equation}
  H_{\rm bond}^{\rm dir}
    = \sum_{m,n=0}^{2} V_{mn}^{\rm dir}\,
       \ket{m}\!\bra{m}_j \otimes \ket{n}\!\bra{n}_{j+1},
  \label{eq:Hbond_dir_diag}
\end{equation}
where the $3\times 3$ matrix
\begin{equation}
  V_{mn}^{\rm dir} = \frac{\Cvi}{d_{mn}^6},
  \qquad
  d_{mn} \equiv \bigl|\mathbf{r}_{j,m} - \mathbf{r}_{j+1,n}\bigr|,
  \label{eq:Vdir}
\end{equation}
is the inter-cell pair interaction between vertex $m$ of the left
cell and vertex $n$ of the right cell. At $\alpha = 0$ the nine
inter-cell distances collapse to four distinct values by the mirror
symmetry of the configuration about the bond axis; for generic
$\alpha$ the six off-diagonal distances are all distinct (seven
distinct values in all, the three same-vertex separations remaining
pinned at $d_{mm} = R$ for every $\alpha$ because the two cells are
parallel translates), and it is precisely this loss of
symmetry under rotation that will generate the chiral phase.

\subsubsection{Fourier decomposition}

To compare Eq.~\eqref{eq:Hbond_dir_diag} with the chiral clock
coupling, we project $V^{\rm dir}$ onto the $\Z_3$ Fourier basis of
products of clock operators. Using the identity
$\ket{m}\!\bra{m} = \tfrac{1}{3}\sum_p \om^{-pm} Z^p$, the bond
Hamiltonian becomes
\begin{equation}
  H_{\rm bond}^{\rm dir}
    = \sum_{p,p'=0}^{2} h_{pp'}^{\rm dir}\, Z_j^p\, Z_{j+1}^{p'},
  \label{eq:hpq_def}
\end{equation}
with the nine complex Fourier coefficients
\begin{equation}
  h_{pp'}^{\rm dir}
    = \frac{1}{9}\sum_{m,n=0}^{2} V_{mn}^{\rm dir}\,
       \om^{-pm - p'n}.
  \label{eq:hpq_formula}
\end{equation}
Reality of $V^{\rm dir}$ forces
$(h_{p,p'}^{\rm dir})^{\ast} = h_{-p,-p'}^{\rm dir}$, leaving four
independent complex amplitudes plus the real constant $h_{00}^{\rm
dir}$.

\subsubsection{Three categories of terms}

The global $\Z_3$ symmetry of the chiral clock model is generated
on a bond by $Q_j Q_{j+1} = X_j X_{j+1}$, and the commutator
$X^a Z^p X^{-a} = \om^{-pa} Z^p$ implies that $Z_j^p Z_{j+1}^{p'}$ is
$\Z_3$-symmetric if and only if
\begin{equation}
  p + p' \equiv 0 \pmod 3.
  \label{eq:Z3_selection}
\end{equation}
Equation~\eqref{eq:Z3_selection} sorts the entries of Eq.~\eqref{eq:hpq_def}
into three physically distinct categories:

\paragraph*{$\Z_3$-symmetric two-body.}
The off-diagonal $\Z_3$-symmetric entries are $h_{12}^{\rm dir}$ and
its conjugate $h_{21}^{\rm dir} = (h_{12}^{\rm dir})^{\ast}$. They
combine into a term
$h_{12}^{\rm dir}\,Z_j Z_{j+1}^\dagger + \hc$, structurally identical
to the chiral coupling in Eq.~\eqref{eq:ccm}. This is the only
$\Z_3$-symmetric two-body term in the bond, but the bare
$h_{12}^{\rm dir}$ is not itself the CCM coupling $-J\,e^{i\phi}$.
The identification is finalized in
Sec.~\ref{sec:total_bond_interaction}, after the ancilla
cancellation of Sec.~\ref{sec:symmetry_elimination} sets the full
chiral coupling to $h_{12}^{\rm tot} = h_{12}^{\rm dir} +
h_{12}^{\rm anc}$ (Eq.~\eqref{eq:h_tot}).

\paragraph*{$\Z_3$-breaking two-body.}
The diagonal off-symmetry entries $h_{11}^{\rm dir}$ and
$h_{22}^{\rm dir} = (h_{11}^{\rm dir})^{\ast}$ enter as
$h_{11}^{\rm dir}\,Z_j Z_{j+1} + \hc$. They are not $\Z_3$-symmetric
($p + p' = 2 \not\equiv 0$), and they cannot be removed by any local
single-site operation. Canceling them is the central task of
Sec.~\ref{sec:symmetry_elimination}.

\paragraph*{$\Z_3$-breaking one-body.}
The remaining non-$\Z_3$-symmetric entries $h_{p,0}^{\rm dir}$ and
$h_{0,p'}^{\rm dir}$ act on a single cell of the bond at a time,
contributing terms like $h_{10}^{\rm dir}\,Z_j + \hc$. Such terms
look like vertex-dependent detunings on the qutrit and can therefore
be absorbed by tuning the local detunings of the cell atoms, as we
will exploit in Sec.~\ref{sec:symmetry_elimination_onebody}.

\subsubsection{Chirality from rotation, \texorpdfstring{$\Z_3$}{Z3}-breaking from geometry}

Two independent mechanisms control the entries of $h^{\rm dir}$.
First, the rotation angle $\alpha$ controls the chiral phase. At
$\alpha = 0$ the bond geometry is mirror-symmetric about the bond
axis; the Fourier decomposition is then constrained to give
$h_{12}^{\rm dir} \in \mathbb{R}$, so there is no chirality. For
generic $\alpha$ the mirror is broken and
$\mathrm{Im}\, h_{12}^{\rm dir} \neq 0$, supplying the chiral
phase ``for free.''

Second, the bond axis itself breaks the single-cell $C_3$ invariance
that was responsible for the $\Z_3$ symmetry of the isolated cell
(Sec.~\ref{sec:cell_encoding}). As a consequence the
$\Z_3$-breaking entries $h_{11}^{\rm dir}$, $h_{10}^{\rm dir}$,
and $h_{01}^{\rm dir}$ are nonzero already at $\alpha = 0$ and
remain nonzero for any $\alpha$. The rotation has no
symmetry-restoring effect; only the chirality changes with $\alpha$.

\subsubsection{Leading-order structure for \texorpdfstring{$R \gg a$}{R >> a}}
\label{sec:direct_leading_order}

Both qualitative claims of the previous subsubsection are made
quantitative by expanding $V_{mn}^{\rm dir}$ in the small parameter
$\eta \equiv \rho / R = a / (R \sqrt{3})$, where $\rho$ is the
triangle's circumradius. Expanding $V_{mn}^{\rm dir}$, performing
the $\Z_3$ Fourier sums of Eq.~\eqref{eq:hpq_formula}, and keeping
each entry at its leading structural order (retaining in addition
the $O(\eta^3)$ imaginary part of $h_{12}^{\rm dir}$, where the
chirality first appears) yields
\begin{equation}
\begin{aligned}
  h_{10}^{\rm dir} &\simeq +3 \eta V_0\, e^{i \alpha}, \quad
  h_{01}^{\rm dir} \simeq -3 \eta V_0\, e^{i \alpha}, \\
  h_{11}^{\rm dir} &\simeq -12\, \eta^2 V_0\, e^{i 2\alpha}, \\
  h_{12}^{\rm dir} &\simeq -9\, \eta^2 V_0
                       \;+\; 60\, i\, \eta^3 V_0\, \sin 3 \alpha,
\end{aligned}
  \label{eq:hpq_LO}
\end{equation}
and $h_{00}^{\rm dir} \simeq V_0$, with $V_0 \equiv \Cvi / R^6$.
The full derivation, with every entry carried to a uniform
$O(\eta^3)$, is in Appendix~\ref{app:direct_analytics};
Hermiticity $(h_{p, q}^{{\rm dir}})^{\ast} = h_{-p, -q}^{\rm dir}$ fixes
the remaining entries. Equation~\eqref{eq:hpq_LO} is a qualitative estimation, not a precise description. At the operating geometry of
Sec.~\ref{sec:effective_ccm} we have $\eta \simeq \etaval$ and the
next-order corrections are not parametrically small, so the leading-order
expressions are not accurate enough to set the operating point. That
is done at all orders, numerically, by the calculation that
produced Eq.~\eqref{eq:hpq_values}. What survives the expansion to
all orders, however, are the symmetry and scaling patterns of
Eq.~\eqref{eq:hpq_LO}, which we use to anchor three structural
observations:

\begin{itemize}
\item Both the $\Z_3$-breaking two-body magnitude $|h_{11}^{\rm dir}|$
  and the achiral $\Z_3$-symmetric coupling
  $\mathrm{Re}\, h_{12}^{\rm dir}$ are $O(\eta^2)$. The direct
  interaction is therefore comparably $\Z_3$-breaking and
  chiral-clock-like regardless of geometry, which is why the design
  in Sec.~\ref{sec:symmetry_elimination} requires a genuine
  cancellation mechanism (the ancillas) rather than a parameter
  choice.
\item The chirality $\mathrm{Im}\, h_{12}^{\rm dir} \propto
  \sin 3 \alpha$ vanishes at the achiral angles $\alpha = n\pi/3$
  ($n \in \Z$) and is generically nonzero otherwise. The rotation
  supplies the chirality ``for free,'' at the cost of one additional
  factor of $\eta$ relative to the achiral coupling.
\item The one-body magnitudes $|h_{p, 0}^{\rm dir}|,
  |h_{0, q}^{\rm dir}|$ are $O(\eta)$, larger than the two-body
  $O(\eta^2)$ couplings at small $\eta$, but absorbable by local
  detunings (Sec.~\ref{sec:symmetry_elimination_onebody}). The
  engineering challenge concerns the two-body $h_{11}^{\rm dir}$,
  not the one-body residue.
\end{itemize}

\subsubsection{Operating-point values}

To put concrete numbers on the four bare magnitudes, we evaluate
Eqs.~\eqref{eq:Vdir} and~\eqref{eq:hpq_formula} at the geometry that
the multi-parameter optimization of Sec.~\ref{sec:effective_ccm} will
eventually settle on:
$R = \Rval\um$, $a = \aval\um$, $\alpha = \alphaval^{\circ}$ (with
$\Cvi = \CSix\GHz\um^6$). We are not making any design choices yet.
The analysis of the bare interaction in this subsection is
geometry-independent, and we use the optimized values only to anchor
the qualitative discussion in numbers one can cross-check.
At this geometry one finds:
\begin{equation}
\begin{aligned}
  |h_{12}^{\rm dir}| &\simeq \hOneTwoMagVal\kHz,
    &\arg h_{12}^{\rm dir} &\simeq \hOneTwoArgVal^{\circ}, \\
  |h_{11}^{\rm dir}| &\simeq \hOneOneMagVal\kHz,
    & & \\
  |h_{10}^{\rm dir}| &\simeq \hOneZeroMagVal\kHz,
    &|h_{01}^{\rm dir}| &\simeq \hZeroOneMagVal\kHz.
\end{aligned}
  \label{eq:hpq_values}
\end{equation}
The numerical pattern is instructive. The bare two-body
$\Z_3$-breaking magnitude $|h_{11}^{\rm dir}|$ is comparable to the
$\Z_3$-symmetric coupling $|h_{12}^{\rm dir}|$ at this geometry (in
fact slightly larger), so the direct interaction by itself is not
even approximately a chiral clock coupling. The one-body magnitudes
are larger still, but, as noted above, they are easy to cancel by
local detunings. The genuine engineering challenge is the
$\Z_3$-breaking two-body term $h_{11}^{\rm dir}$, which we
address next.

%% file: sections/04_symmetry_elimination.tex
\section{Eliminating the bare \texorpdfstring{$\Z_3$}{Z3} symmetry breaking}
\label{sec:symmetry_elimination}

In the previous section we saw that the bare direct
interaction splits into three categories: the $\Z_3$-symmetric
chiral coupling $h_{12}^{\rm dir}$, which will combine with an
ancilla contribution to play the role of $-J e^{i\phi}$
(Sec.~\ref{sec:total_bond_interaction}), together with a
comparable $\Z_3$-breaking two-body coupling $h_{11}^{\rm dir}$
and the larger one-body couplings
$h_{p, 0}^{\rm dir}, h_{0, q}^{\rm dir}$. We now eliminate the
unwanted symmetry-breaking terms by two complementary
mechanisms.

The two-body $\Z_3$-breaking interaction is canceled by adding two ancilla atoms per 
bond (Sec.~\ref{sec:ancilla_construction}). The ancillas adiabatically
follow the qutrit configuration owing to the timescale separation
between the fast ancilla dynamics (set by the Rabi frequency $\Omega$) and the slow
qutrit dynamics (set by the $\Z_3$-symmetric chiral coupling $J$ of
the effective low-energy CCM Hamiltonian), and their state-dependent eigenenergy
supplies an effective qutrit--qutrit interaction whose Fourier
coefficient $h_{11}^{\rm anc}$ can be made to cancel
$h_{11}^{\rm dir}$. Tuning the six per-bond free parameters (the
positions $(x_A, y_A), (x_B, y_B)$ and the detunings
$\Delta_A, \Delta_B$) drives
$h_{11}^{\rm tot} = h_{11}^{\rm dir} + h_{11}^{\rm anc}$ to zero
while leaving $h_{12}^{\rm tot}$ large and chiral, i.e., with a nonzero imaginary part.
The uncanceled one-body $\Z_3$ breaking is handled in Sec.~\ref{sec:symmetry_elimination_onebody},
where per-vertex local detuning offsets absorb the qutrit state-dependent average shifts.

\subsection{Two-body \texorpdfstring{$\Z_3$}{Z3}-symmetry breaking elimination}
\label{sec:ancilla_construction}

The geometric origin of $h_{11}^{\rm dir} \neq 0$, established in
Sec.~\ref{sec:direct_interactions}, is that the bond axis breaks
the single-cell $C_3$ invariance: the nine inter-cell distances
$d_{mn}$ do not form a circulant matrix in the two-qutrit 
logical basis $\ket{m}_j \otimes \ket{n}_{j+1}$, so the direct
interaction matrix $V_{mn}^{\rm dir}$ has both $\Z_3$-symmetric and
$\Z_3$-breaking components. No single-cell operation can cancel a
two-body term, and the minimal solution is to introduce, on each
bond, two additional atoms (ancillas $A$ and $B$,
see Fig.~\ref{fig:bond}) whose vdW interaction with the qutrits supplies
a second two-body contribution that destructively interferes with
$h_{11}^{\rm dir}$. A single ancilla would not suffice: driving the
complex $h_{11}^{\rm tot}$ to zero imposes two real conditions, and
holding the complex $h_{12}^{\rm tot}$ at its target imposes two
more, so an ancilla's three parameters (coordinates $x, y$ and the
detuning $\Delta$) cannot meet all four. With two ancillas (six
parameters) the two coefficients can be controlled approximately
independently.

The ancillas sit at fixed positions in the bond plane: ancilla
$A$ at $(x_A, y_A)$ on one side of the bond axis and ancilla
$B$ at $(x_B, y_B)$ on the other, with neither lying on any
single-cell axis of symmetry. This asymmetric placement turns out
to be advantageous for the generation of chirality: constraining
the pair to mirror images about the bond axis (with equal
detunings) would halve the six free parameters back to the
insufficient three, whereas the asymmetric pair retains enough
freedom to cancel $h_{11}^{\rm tot}$ without spending
$\mathrm{Im}\, h_{12}^{\rm tot}$.
Each ancilla also carries its own local detuning $\Delta_A, \Delta_B$,
completing the six-parameter knob set
$\{x_A, y_A, \Delta_A, x_B, y_B, \Delta_B\}$. The operating-point
geometry of Sec.~\ref{sec:effective_ccm} places both ancillas
on the bare Rabi resonance, $\Delta_A = \Delta_B = 0$.

Both ancillas are driven by the same global Rabi field $\Omega$ as
the cell atoms, so their dynamics are governed by the microscopic
Hamiltonian~\eqref{eq:ryd} restricted to the ancilla degrees of
freedom plus their vdW coupling to the qutrits. The Rabi rate
$\Omega \simeq \Omegaval\MHz$ exceeds by more than an order of magnitude
the qutrit-dynamics rate set by the $\Z_3$-symmetric chiral
coupling $J \simeq \Jval\kHz$ of the effective low-energy
Hamiltonian [Eq.~\eqref{eq:ccm}; $J = |h_{12}^{\rm tot}|$ as
obtained in Sec.~\ref{sec:total_bond_interaction}]. Although $J$
is itself a nonlinear function of the microscopic parameters, at
the operating point this separation is wide enough to treat the
ancilla in the Born--Oppenheimer limit: we substitute its
qutrit-configuration-dependent Rabi-dressed ground-state energy
$E_{\rm anc}(m, n)$ for the ancilla degree of freedom in the
effective qutrit Hamiltonian. We obtain $E_{\rm anc}(m, n)$ in
the next subsubsection.

\subsubsection{Rabi-dressed ancillas}
\label{sec:bo_derivation}

For a qutrit configuration $(m, n)$, cell $j$ has its single
excitation at vertex $m$ and cell $j+1$ at vertex $n$. Each
ancilla $a \in \{A, B\}$ then sees a $(m, n)$-dependent vdW shift
from the two excited atoms,
\begin{equation}
  V_a^{\rm shift}(m, n) =
   \frac{\Cvi}{|\mathbf{r}_a - \mathbf{r}_{j, m}|^6}
  + \frac{\Cvi}{|\mathbf{r}_a - \mathbf{r}_{j+1, n}|^6},
  \label{eq:V_anc_shift}
\end{equation}
which is the only $(m, n)$-dependent term in the ancilla
Hamiltonian.

If the ancilla--ancilla vdW $V_{AB}$ were negligible, each ancilla
could be diagonalized independently. In the rotating frame and in
the $\{\ket{g}_a, \ket{r}_a\}$ basis, the single-ancilla
Hamiltonian would be the $2 \times 2$ block
\begin{equation}
  H_a^{(m, n)} =
  \begin{pmatrix}
    0 & \Omega/2 \\
    \Omega/2 & V_a^{\rm shift}(m, n) - \Delta_a
  \end{pmatrix},
  \label{eq:H_anc_2x2}
\end{equation}
with lower eigenvalue $E_a(m, n)$, and the bond would receive the
separable contribution $E_A(m, n) + E_B(m, n)$. However, at the 
operating-point ancilla positions, $|\mathbf{r}_A - \mathbf{r}_B|$
is comparable to $R$, so
\begin{equation}
  V_{AB} = \frac{\Cvi}{|\mathbf{r}_A - \mathbf{r}_B|^6}
       \simeq \VABval\kHz \simeq \Omega/10
  \label{eq:V_AB}
\end{equation}
competes with the level splittings that determine the dressed
ground state of the ancilla pair and cannot be consistently
dropped: omitting it measurably degrades the cancellation of
$h_{11}^{\rm dir}$ achieved in
Sec.~\ref{sec:total_bond_interaction}. We
therefore retain $V_{AB}$ and work with the joint $4 \times 4$
Hamiltonian in the two-ancilla product basis
$\{\ket{gg}_{AB}, \ket{gr}_{AB}, \ket{rg}_{AB}, \ket{rr}_{AB}\}$,
\begin{equation}
  H_{AB}^{(m, n)} =
  \begin{pmatrix}
    0 & \Omega/2 & \Omega/2 & 0 \\
    \Omega/2 & D_B & 0 & \Omega/2 \\
    \Omega/2 & 0 & D_A & \Omega/2 \\
    0 & \Omega/2 & \Omega/2 & D_A + D_B + V_{AB}
  \end{pmatrix},
  \label{eq:H_AB_4x4}
\end{equation}
with $D_a \equiv V_a^{\rm shift}(m, n) - \Delta_a$. The
off-diagonal $\Omega/2$ entries couple states that differ by a
single ancilla flip; the global Rabi drive does not drive
$\ket{gg}_{AB} \leftrightarrow \ket{rr}_{AB}$ at first order,
since flipping both ancillas simultaneously would require a
two-photon process absent from the single-photon drive of
Eq.~\eqref{eq:ryd}.\footnote{The rotating-wave approximation
underlying Eq.~\eqref{eq:ryd} forbids a direct
$\ket{gg}_{AB} \leftrightarrow \ket{rr}_{AB}$ matrix element at
all orders in the resonant Rabi drive $\Omega$. Counter-rotating
(Bloch--Siegert) corrections generate it at order
$(\Omega/\omega_L)^2 \sim 10^{-18}$ for the optical-frequency
drives used in Rydberg arrays, and are entirely negligible.
Two-photon excitation schemes via an intermediate level are
similarly safe: a direct two-atom
$\ket{gg}_{AB} \to \ket{rr}_{AB}$ transition appears only as a
four-photon process, suppressed by further powers of
$\Omega/\Delta_{\rm int}$.} At the operating-point choice
$\Delta_A = \Delta_B = 0$ the textbook adiabatic-elimination
shift $\sim -\Omega^2 / D_a$ would require all the effective
detunings $D_a$ to be large compared with $\Omega$, whereas here
they span from below $\Omega$ to a few times $\Omega$, so
we diagonalize Eq.~\eqref{eq:H_AB_4x4} numerically to obtain the
qutrit-state-dependent lowest eigenvalue $E_{\rm anc}(m, n)$.

\subsubsection{Ancilla-mediated two-qutrit interaction}
\label{sec:matrix_decomposition}

The qutrit-state-dependent eigenenergy $E_{\rm anc}(m, n)$ from
Eq.~\eqref{eq:H_AB_4x4} feeds back into the qutrit Hamiltonian as
the effective bond contribution
\begin{equation}
  H^{\rm anc}_{\rm eff}
    = \sum_{m, n = 0}^{2} E_{\rm anc}(m, n)\,
       \ket{m}\!\bra{m}_j \otimes \ket{n}\!\bra{n}_{j+1}.
  \label{eq:H_anc_eff}
\end{equation}
The nine matrix elements $E_{\rm anc}(m, n)$ generally mix three
distinct physical contents: an overall constant that shifts
every qutrit configuration uniformly, two single-cell shifts
that look like vertex-dependent local detunings on cells $j$ and
$j+1$ separately, and a genuine two-qutrit interaction. Only the
last of these can cancel $h_{11}^{\rm dir}$; the others have to
be isolated and handled separately.

The decomposition that achieves this cleanly is
\begin{equation}
  E_{\rm anc}(m, n)
    = E_0 + u_m + v_n + V_{mn}^{\rm anc, 2b},
  \label{eq:decomp}
\end{equation}
with $E_0 = \tfrac{1}{9} \sum_{m, n} E_{\rm anc}(m, n)$ the
overall mean,
$u_m = \tfrac{1}{3} \sum_n E_{\rm anc}(m, n) - E_0$ and
$v_n = \tfrac{1}{3} \sum_m E_{\rm anc}(m, n) - E_0$ partial means
over one cell with the constant subtracted, and
$V_{mn}^{\rm anc, 2b}$ the residue defined by
Eq.~\eqref{eq:decomp}. The averages here are the operator partial
traces of $H^{\rm anc}_{\rm eff}$ on each cell, normalized by
the neighbor cell's dimension and with the trivial overall
constant peeled off.

Operationally, $\tfrac{1}{3}\sum_n E_{\rm anc}(m, n)$ is the
ancilla energy that the cell-$j$ qutrit feels when cell $j{+}1$
is averaged uniformly over its three states. The quantity $u_m$
is the deviation of this average from the overall mean $E_0$,
and therefore captures the part of $E_{\rm anc}$ that depends on
cell $j$'s state alone: after the global $E_0$ shift is
removed and cell $j{+}1$'s state is averaged out, $u_m$ is what
is left. Symmetrically for $v_n$. By construction
$\sum_m u_m = \sum_n v_n = 0$, which is what makes each one-body
shift a genuinely single-cell operator: traceless on its own
cell, so it cannot conceal additional constant content. The
residue $V_{mn}^{\rm anc, 2b}$ then automatically inherits the
analogous mean-zero property,
\begin{equation}
  \sum_m V_{mn}^{\rm anc, 2b} = 0 \;\;\forall n,
  \qquad
  \sum_n V_{mn}^{\rm anc, 2b} = 0 \;\;\forall m,
  \label{eq:V2b_meanzero}
\end{equation}
which is the precise statement that it carries neither constant
nor one-body content. Its $\Z_3$ Fourier coefficients
$h_{pq}^{\rm anc}$ have support only on modes with $p \neq 0$
and $q \neq 0$, exactly the two-body coefficients that
interfere with $h_{pq}^{\rm dir}$ in
Sec.~\ref{sec:total_bond_interaction}.

In the qutrit Hamiltonian, the three pieces play distinct roles.
The constant $E_0$ shifts the bond energy uniformly and drops
out of the dynamics. The one-body shifts $u_m, v_n$ act exactly
like vertex-dependent additions to the local detunings on cells
$j$ and $j+1$ (the cell-$j$ qutrit in state $\ket{m}$
acquires the extra energy $u_m$ irrespective of cell $j{+}1$'s
state) and are absorbed alongside the direct interaction's
one-body shifts in Sec.~\ref{sec:symmetry_elimination_onebody}. Only
$V_{mn}^{\rm anc, 2b}$ describes a genuine two-qutrit
interaction.

\subsubsection{Total bond interaction and the cancellation of \texorpdfstring{$h_{11}$}{h\_11}}
\label{sec:total_bond_interaction}

The combined two-cell coupling matrix at this stage of the
construction is
\begin{equation}
  V_{mn}^{\rm tot} = V_{mn}^{\rm dir} + V_{mn}^{\rm anc, 2b},
\end{equation}
with corresponding $\Z_3$ Fourier coefficients
\begin{equation}
  h_{pq}^{\rm tot} = h_{pq}^{\rm dir} + h_{pq}^{\rm anc}.
  \label{eq:h_tot}
\end{equation}
Matching the $\Z_3$-symmetric component to the CCM convention of
Eqs.~\eqref{eq:ccm} and~\eqref{eq:Hbond_dir_diag} sets
\begin{equation}
  -J\, e^{i \phi} = h_{12}^{\rm tot},
  \label{eq:J_phi_extract}
\end{equation}
so $|h_{12}^{\rm tot}|$ is the CCM coupling $J$ and $\phi$ is
read off from $\arg h_{12}^{\rm tot} - \pi$ (the $\pi$ shift
following from the overall sign of the chiral clock coupling in
Eq.~\eqref{eq:ccm}). The six ancilla knobs
$\{x_A, y_A, \Delta_A, x_B, y_B, \Delta_B\}$ are tuned to drive
$h_{11}^{\rm tot}$ to zero while preserving the chirality; the
joint optimization over the bond geometry ($a$, $R$, $\alpha$)
and the six ancilla parameters appears in
Sec.~\ref{sec:effective_ccm}.

At the operating geometry the ancilla coefficient
$|h_{11}^{\rm anc}| \simeq \hOneOneAncMagVal\kHz$ matches
$|h_{11}^{\rm dir}| \simeq \hOneOneMagVal\kHz$ to within
${\simeq}\,\hOneOneMagMismatch\,\%$ in magnitude and sits within
${\simeq}\,\hOneOnePhaseOffset^{\circ}$ of $\pi$ in phase (the
ancilla positions and the
operating-point choice $\Delta_A = \Delta_B = 0$ have been picked
precisely so the two destructively interfere), and the residual
is suppressed to
\begin{equation}
  |h_{11}^{\rm tot}| \simeq \hOneOneTotMagVal\kHz
    \simeq \hOneOneSuppress\,|h_{11}^{\rm dir}|,
\end{equation}
more than an order of magnitude below the bare bond's $\Z_3$-breaking.
The chiral clock coupling extracted from $h_{12}^{\rm tot}$ is
$|h_{12}^{\rm tot}| \simeq \hOneTwoTotMagVal\kHz$ at phase
$\arg h_{12}^{\rm tot} \simeq \hOneTwoTotArgVal^{\circ}$: the
ancillas leave the chiral coupling essentially intact, with
$|h_{12}^{\rm tot}| \simeq \hOneTwoPreserve\,\%$ of the bare
magnitude $|h_{12}^{\rm dir}|$, and the chirality proper (the
imaginary part of $h_{12}$) is, if anything, mildly
enhanced. The phase $\phi$ follows immediately from
Eq.~\eqref{eq:J_phi_extract} as $\phi = \arg[-h_{12}^{\rm tot}] \simeq \phival^{\circ}$, the operating point of
Sec.~\ref{sec:effective_ccm}.

We now turn to inter-bond cross-talk. The derivation
above treats a single bond in isolation: the two ancillas of bond
$\{j, j+1\}$ couple only to the two qutrits of that bond. In a
longer chain (Sec.~\ref{sec:effective_ccm}), three further
channels open. First, each ancilla also couples to the qutrits of
the neighboring bonds $\{j-1, j\}$ and $\{j+1, j+2\}$; second,
non-nearest-neighbor qutrit--qutrit vdW between cells separated
by more than one bond adds another set of terms. Both of these
qutrit-coupled channels are damped by the $1/d^6$ scaling that
makes the intra-bond interaction itself short-ranged: every
separation $d_{\rm crosstalk}$ involved exceeds the bond length
$R$, so each term carries a small factor
$(R/d_{\rm crosstalk})^6$ relative to its on-bond counterpart.
The third channel enjoys no such suppression: the ancilla pattern
repeats with the cell period, so the ancillas of adjacent bonds
sit at separation exactly $R$, and their mutual vdW coupling is
comparable to the on-bond $V_{AB}$ of Eq.~\eqref{eq:V_AB}. This
geometrically unsuppressed ancilla--ancilla channel is the
dominant source of the uncanceled inter-bond cross-talk; it
enters the qutrit dynamics only through the ancillas'
dressed-state response, and is fully included in the chain
Born--Oppenheimer treatment of Sec.~\ref{sec:edge_mode_scaling}
and in the exact microscopic diagonalization of
Sec.~\ref{sec:microscopic_validation}. These channels are
incorporated into the design: the operating-point optimization
of Sec.~\ref{sec:effective_ccm}
(Appendix~\ref{app:operating_point}) cancels $h_{11}^{\rm tot}$
at the interior bond of a chain (inter-bond cross-talk
included) rather than on an isolated bond, the residual
one-body fields that the cross-talk imprints are absorbed by the
chain-aware detuning recalibration of
Sec.~\ref{sec:edge_mode_scaling}, and the exact diagonalization
sets the quantitative bound on whatever remains.

\subsection{One-body \texorpdfstring{$\Z_3$}{Z3}-symmetry breaking elimination}
\label{sec:symmetry_elimination_onebody}

With the two-body $\Z_3$ breaking suppressed in
Sec.~\ref{sec:ancilla_construction}, the bond Hamiltonian still
carries one-body $\Z_3$-breaking content from two sources. The
decomposition Eq.~\eqref{eq:decomp} of the ancilla-mediated piece
$E_{\rm anc}(m, n)$ produced one-body shifts $u_m, v_n$ alongside
the two-body residue $V_{mn}^{\rm anc, 2b}$, and the direct bond
energy $V_{mn}^{\rm dir}$ carries analogous bare one-body content,
quantified in Sec.~\ref{sec:direct_interactions} by the Fourier
coefficients $|h_{p, 0}^{\rm dir}| \simeq \hOneZeroMagVal\kHz$
and $|h_{0, q}^{\rm dir}| \simeq \hZeroOneMagVal\kHz$. Both add
into the full bond energy
\begin{equation}
  E_{mn}^{\rm bond} \equiv V_{mn}^{\rm dir} + E_{\rm anc}(m, n),
  \label{eq:E_bond}
\end{equation}
and applying the same partial-mean prescription as in
Eq.~\eqref{eq:decomp} to $E_{mn}^{\rm bond}$ extracts the total
one-body shifts on each cell:
\begin{equation}
\begin{aligned}
  u_m^{\rm tot} &= \tfrac{1}{3} \sum_n E_{mn}^{\rm bond}
                 - \tfrac{1}{9} \sum_{m, n} E_{mn}^{\rm bond},
  \\
  v_n^{\rm tot} &= \tfrac{1}{3} \sum_m E_{mn}^{\rm bond}
                 - \tfrac{1}{9} \sum_{m, n} E_{mn}^{\rm bond}.
\end{aligned}
  \label{eq:um_vn_def}
\end{equation}
Both are mean-zero by construction, $\sum_m u_m^{\rm tot} =
\sum_n v_n^{\rm tot} = 0$, and carry the same operational meaning
as in Eq.~\eqref{eq:decomp}: the energy a cell's state acquires
on average over the neighbor's states, with the constant removed.

The $u_m^{\rm tot}$ shifts add to the energy of the qutrit state
$\ket{m}$ on cell $j$ irrespective of the neighbor's state, and
look therefore like vertex-dependent detunings on cell $j$. Because
the detuning enters Eq.~\eqref{eq:ryd} as $-\Delta_i n_i$, a positive
offset lowers the energy of $\ket{m}$, so the shifts are removed by
augmenting each cell atom's local detuning by the matching offset,
$\Delta_m^{(j)} = \Delta_{\rm cell} + \delta\Delta_m^{(j)}$: the diagonal
energy of $\ket{m}$, its total shift minus $\delta\Delta_m^{(j)}$, then
vanishes. A cell is the left member of the bond to
its right, where it picks up $u_m^{\rm tot}$, and the right
member of the bond to its left, where it picks up $v_m^{\rm tot}$; its
detuning superposes the two contributions. For an $L$-cell chain the
two end cells lie on a single bond and carry one term, while every
interior cell carries both:
\begin{equation}
  \delta\Delta_m^{(j)} =
  \begin{cases}
    u_m^{\rm tot},                 & j = 1,\\[2pt]
    u_m^{\rm tot} + v_m^{\rm tot}, & 2 \le j \le L-1,\\[2pt]
    v_m^{\rm tot},                 & j = L.
  \end{cases}
  \label{eq:detuning_offset}
\end{equation}
(How this bond-by-bond superposition
fares against the inter-bond cross-talk of the full chain, and how
it is refined, is the subject of
Sec.~\ref{sec:edge_mode_scaling}.)

Both the direct vdW and the ancilla-mediated
piece contribute generically nonzero patterns of
$u_m^{\rm tot}, v_n^{\rm tot}$ on every vertex, so the offsets
are per-vertex, not per-cell: the three vertices of a
given cell sit at different distances from the bond's ancillas
and neighboring qutrits, and feel different shifts. Their values at the operating point of
Sec.~\ref{sec:operating_point} are collected in
Table~\ref{tab:operating_point}, alongside the design parameters
that determine them; each triple is mean-zero, as
Eq.~\eqref{eq:um_vn_def} requires.

The bare cell parameters therefore lose the manifest $C_3$
invariance that Sec.~\ref{sec:cell_encoding} exhibited, but only
mildly: the largest offset, $\delDeltaMax\kHz$, is about
$\cThreeBreakPct\,\%$ of $\Delta_{\rm cell} \simeq
\Dcellval\MHz$.
However, this parameter-level $C_3$ breaking does not jeopardize
the qutrit encoding. What the offsets accomplish is exactly the
cancellation of the equal-and-opposite $C_3$-breaking that the
inter-cell interactions generate: the offset $\delta\Delta_m^{(j)}$ of
Eq.~\eqref{eq:detuning_offset} cancels, vertex by vertex, the one-body
energy the inter-cell terms imprint: $u_m^{\rm tot}$ from the bond on
one side, $v_m^{\rm tot}$ from the bond on the other. In the effective
qutrit Hamiltonian, the three logical states
$\ket{0}, \ket{1}, \ket{2}$ on each cell are therefore degenerate
(no diagonal field), and the inter-cell dynamics is
$\Z_3$-symmetric.

%% file: sections/05_effective_hamiltonian.tex
\section{Effective low-energy \texorpdfstring{$\Z_3$}{Z3} CCM Hamiltonian}
\label{sec:effective_ccm}

Sections~\ref{sec:implementation} and~\ref{sec:symmetry_elimination}
reduced the globally driven Rydberg array to an effective qutrit chain
of the $\Z_3$ chiral clock form, Eq.~\eqref{eq:ccm}: the single-cell
analysis supplied the transverse field $f$ (Sec.~\ref{sec:cell_encoding}),
the rotated direct interaction supplied a chiral $\Z_3$-symmetric coupling
$h_{12}^{\rm tot} = -J e^{i\phi}$ (Sec.~\ref{sec:total_bond_interaction}),
and two ancillas per bond together with per-vertex detuning offsets
removed the two- and one-body $\Z_3$-breaking
(Sec.~\ref{sec:symmetry_elimination}). Two tasks remain before this
construction is a concrete proposal. First, the microscopic design still
carries a sizable parameter freedom, which must be fixed at a single
operating point that places the effective model sufficiently deep in
the ordered (topological) phase while respecting the hardware restrictions
of a real device. Second, the effective description is itself an
approximation: assembled bond by bond, it omits the inter-bond cross-talk
of an extended chain. The cross-talk must therefore be both
corrected, by recalibrating the per-vertex detunings for the
chain environment (Sec.~\ref{sec:edge_mode_scaling}), and
checked against an exact diagonalization of the full microscopic
Hamiltonian. This section addresses both:
Sec.~\ref{sec:operating_point} fixes and tabulates the operating point,
and Secs.~\ref{sec:microscopic_validation}--\ref{sec:edge_mode_scaling}
validate it against the microscopic spectrum, closing the parafermion
edge-mode story opened in Sec.~\ref{sec:ccm_parafermions}.

\subsection{The operating point}
\label{sec:operating_point}

The microscopic design has ten continuous parameters. The bond geometry
contributes four: the triangle side $a$, the inter-cell separation $R$,
the rotation angle $\alpha$, and the common cell detuning $\Dtri$. The
two ancillas contribute six more: their in-plane coordinates and local
detunings, $\{x_A, y_A, \Delta_A, x_B, y_B, \Delta_B\}$. The global Rabi
frequency $\Omega$ is shared by every atom and is the common control
against which the ratio $f/G$ and the $h_{11}$ cancellation below are
calibrated; it is held fixed at $\Omega \simeq \Omegaval\MHz$ as an
input rather than optimized, its value trading the gap scale $G$
against the Born--Oppenheimer condition $\Omega \gg J$
(Appendix~\ref{app:operating_point}).

These ten parameters are fixed by a multi-objective optimization that
balances four physical requirements, subject to the QuEra Aquila hardware
constraints~\cite{Wurtz2023} of Table~\ref{tab:constraints}:
\begin{enumerate}
  \item a large chiral gap scale $G = J\,|\sin 3\phi|$
    [Eq.~\eqref{eq:G_def}]: at fixed $f/G$ and $\phi$ every many-body
    gap of the ordered phase scales with $G$, so maximizing it widens
    all gaps relative to the platform's finite coherence window;
  \item a small control ratio $f/G$, placing the effective model as deep
    as possible inside the ordered phase rather than near the transition;
    the optimization caps the ratio at approximately $0.70$, and the
    realized grid-rounded point sits at $f/G \simeq \fOverGval$, the
    topological reference point of Fig.~\ref{fig:ccm_spectrum};
  \item a large single-cell protection gap
    $\Gamma_{\rm cell} = \min(\Dtri,\, \Utri - \Dtri)$, which isolates
    the logical qutrit manifold from the empty and doubly excited sectors
    [Fig.~\ref{fig:cell}]; in the search it is enforced through the
    admissible range of $\Dtri$ (Appendix~\ref{app:operating_point});
  \item a robust cancellation of the $\Z_3$-breaking two-body coupling
    $h_{11}$, evaluated not for an isolated bond but for a bond embedded
    in the chain, so that the cancellation survives the inter-bond cross-talk
    that an extended array introduces.
\end{enumerate}
The first three are single-bond (indeed single-cell) properties; the
fourth is what forces the chain to be treated as a whole, and motivates
the validation of Sec.~\ref{sec:edge_mode_scaling}. The optimization
itself (the decision vector, the objective, and the local search that
locates the cancellation) is detailed in
Appendix~\ref{app:operating_point}; here we record its outcome.

\begin{table}[tb]
\centering
\caption{%
QuEra Aquila hardware constraints. The static rows bound the design and
are respected by the operating-point optimization; the maximum evolution
time instead bounds the total programmed duration, including preparation
and subsequent hold (Sec.~\ref{sec:realization}), and does not enter
the static design. The platform drives the
$\ket{r} = \lvert 70S_{1/2}\rangle$ Rydberg state with van der Waals
coefficient $\Cvi \simeq \CSix\GHz\um^6$ under a
global Rabi and phase drive; the global-channel rows follow the platform
whitepaper~\cite{Wurtz2023}, the local-detuning amplitude its device
documentation~\cite{BraketAquila}. The local channel supplies the
per-atom detunings of Table~\ref{tab:operating_point}, an experimental
capability discussed at the end of this section.}
\label{tab:constraints}
\begin{ruledtabular}
\begin{tabular}{lr}
Constraint & Value \\
\colrule
Maximum Rabi frequency $\Omega$        & $\le \rabiMaxVal\MHz$ \\
Global detuning range $|\Delta|$       & $\le \detMaxVal\MHz$ \\
Local-detuning amplitude (one-signed)  & $\le \localDetMaxVal\MHz$ \\
Minimum atom spacing                   & $\ge \minSpacingVal\um$ \\
Position accuracy (systematic)         & $\posSysVal\um$ \\
Maximum evolution time                 & $\maxEvolTimeVal\us$ \\
\end{tabular}
\end{ruledtabular}
\end{table}

\begin{table*}[tb]
\centering
\caption{%
The operating point. Left block: the ten microscopic design parameters
(plus the fixed global Rabi frequency $\Omega$) of the Rydberg array.
Right block: the effective
$\Z_3$ CCM
parameters they realize ($J$ and $\phi$ read from the isolated-bond
coupling $h_{12}^{\rm tot}$ of Sec.~\ref{sec:total_bond_interaction}, which
the CCM-comparison dynamics use), together with the single-cell
protection gap and the two-body residual $h_{11}$ evaluated both for an
isolated bond and for the interior bond of a chain
(Sec.~\ref{sec:edge_mode_scaling}; the optimization minimizes the latter).
Bottom block: per-vertex detuning offsets (kHz). Each cell carries one
atom per clock-state vertex $m \in \{0,1,2\}$, detuned to
$\Dtri + \delta\Delta_{m}$. Isolated bond lists the building blocks
$u_m^{\rm tot}, v_m^{\rm tot}$ of
Sec.~\ref{sec:symmetry_elimination_onebody} (the corrections a cell
receives as a bond's left and right member, on the $10\kHz$ grid of
Sec.~\ref{sec:ryd_hamiltonian}); Eq.~\eqref{eq:detuning_offset}
assembles them into the per-cell offset: $u_m^{\rm tot}$ on cell~$1$,
$v_m^{\rm tot}$ on cell~$L$, and $u_m^{\rm tot} + v_m^{\rm tot}$ on every
interior cell. Universal lists the cross-talk-corrected triples
(Sec.~\ref{sec:edge_mode_scaling}) applied directly as
cell~$1$\,/\,interior\,/\,cell~$L$, the chain refinement of
Eq.~\eqref{eq:detuning_offset}, quoted on a $1\kHz$ grid, finer than
the $10\kHz$ input grid of Sec.~\ref{sec:ryd_hamiltonian} on which the
few-kHz recalibration would be invisible. The headline corrected
results below use the exact per-$L$ chain-recalibrated offsets; the
universal triples are the fixed any-$L$ prescription whose adequacy is
quantified in Sec.~\ref{sec:edge_mode_scaling}. The exact chain-recalibrated offsets $\delta \Delta_m^{(j)}$ are shown in Tab.~\ref{tab:chain_detuning_offsets} in App.~\ref{app:operating_point}. All printed triples are
rounded for display, the rounding balanced so that each triple's zero
mean and the interior sum $u_m^{\rm tot} + v_m^{\rm tot}$ hold exactly
as printed.}
\label{tab:operating_point}
\begin{ruledtabular}
\begin{tabular}{llrllr}
\multicolumn{3}{l}{\textit{Microscopic inputs}} &
\multicolumn{3}{l}{\textit{Effective CCM parameters}} \\
\colrule
Triangle side            & $a$            & $\aval\um$ &
  Chiral coupling          & $J$            & $\Jval\kHz$ \\
Inter-cell separation    & $R$            & $\Rval\um$ &
  Chiral phase             & $\phi$         & $\phival^\circ$ \\
Rotation angle           & $\alpha$       & $\alphaval^\circ$ &
  Transverse field         & $f$            & $\fval\kHz$ \\
Cell detuning            & $\Dtri$        & $\Dcellval\MHz$ &
  Chiral gap scale         & $G$            & $\Gval\kHz$ \\
Rabi frequency           & $\Omega$       & $\Omegaval\MHz$ &
  Control ratio            & $f/G$          & $\fOverGval$ \\
Ancilla $A$ $(x_A, y_A)$ & ~              & $(\ancAxVal,\, \ancAyVal)\um$ &
  Protection gap           & $\Gamma_{\rm cell}$ & $\GammaCellVal\MHz$ \\
Ancilla $A$ detuning     & $\Delta_A$     & $\ancAdetVal\MHz$ &
  Residual, isolated bond  & $|h_{11}^{\rm tot}|/J$ & $\hOneOneSingleBondPct\,\%$ \\
Ancilla $B$ $(x_B, y_B)$ & ~              & $(\ancBxVal,\, \ancByVal)\um$ &
  Residual, chain interior & $|h_{11}^{\rm tot}|/J$ & $\hOneOneChainPct\,\%$ \\
Ancilla $B$ detuning     & $\Delta_B$     & $\ancBdetVal\MHz$ &
  ~ & ~ & ~ \\
\colrule
\multicolumn{6}{l}{\textit{Per-vertex detuning offsets} $\delta\Delta_m$ (kHz)} \\[2pt]
\multicolumn{6}{c}{%
\begin{tabular}{c@{\hspace{11pt}}rr@{\hspace{16pt}}rrr}
    & \multicolumn{2}{c}{isolated bond} & \multicolumn{3}{c}{universal (any $L$)} \\
$m$ & $u_m^{\rm tot}$ & $v_m^{\rm tot}$ & first & bulk & last \\[1pt]
$0$ & $\delDeltaJzero$ & $\delDeltaJpzero$ & $\delDeltaUniFirstZero$ & $\delDeltaChainZero$ & $\delDeltaUniLastZero$ \\
$1$ & $\delDeltaJone$  & $\delDeltaJpone$  & $\delDeltaUniFirstOne$  & $\delDeltaChainOne$  & $\delDeltaUniLastOne$  \\
$2$ & $\delDeltaJtwo$  & $\delDeltaJptwo$  & $\delDeltaUniFirstTwo$  & $\delDeltaChainTwo$  & $\delDeltaUniLastTwo$  \\
\end{tabular}} \\
\end{tabular}
\end{ruledtabular}
\end{table*}

Table~\ref{tab:operating_point} collects the result. The per-cell detuning offsets $\delta \Delta_m^{(j)} $ are listed in App.~\ref{app:operating_point}. The microscopic
inputs realize the effective CCM coordinates $J \simeq \Jval\kHz$,
$\phi \simeq \phival^\circ$, and $f \simeq \fval\kHz$, hence
$G \simeq \Gval\kHz$ and $f/G \simeq \fOverGval$. The chiral phase sits
well away from the achiral points $\phi \in \pi\Z/3$ at which $G$ would
vanish, so the chirality is generic; and the protection gap
$\Gamma_{\rm cell} \simeq \GammaCellVal\MHz$ exceeds $J$ by more than two
orders of magnitude, so the logical qutrit is sharply defined throughout. Below, we denote the Rydberg Hamiltonian given in Eq.~\eqref{eq:ryd} with the parameters chosen to be at the operating point as $H_{\rm op}$.

One feature of the operating point anticipates the chain analysis below.
The ancilla cancellation of Sec.~\ref{sec:total_bond_interaction}, applied
to an isolated bond, leaves a residual two-body coupling
$|h_{11}^{\rm tot}|/J \simeq \hOneOneSingleBondPct\,\%$. Re-evaluated for
the interior bond of a chain, where each ancilla also feels the
qutrits of the two neighboring bonds, the residual is instead
$\simeq \hOneOneChainPct\,\%$. The two values refer to the same
microscopic parameters; the gap between them reflects the inter-bond
cross-talk, and the operating point has been chosen to cancel $h_{11}$ in
the chain environment rather than in isolation. The consequence of that
choice is the subject of Sec.~\ref{sec:edge_mode_scaling}.

\subsection{Microscopic validation}
\label{sec:microscopic_validation}

\begin{figure*}[tb]
\centering
\includegraphics[width=\textwidth]{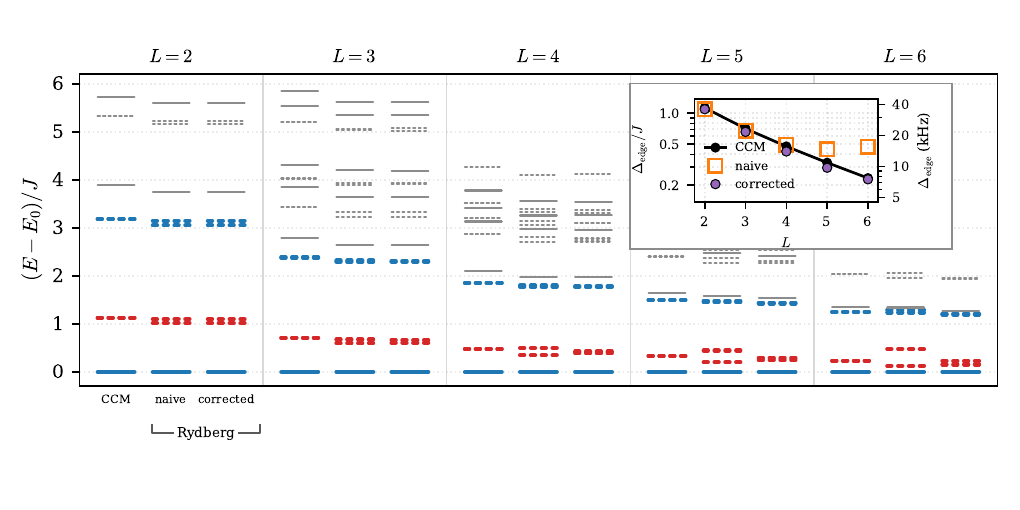}
\caption{%
Low-energy spectrum of the full microscopic Rydberg chain
against the bare $\Z_3$ CCM Eq.~\eqref{eq:ccm} at the extracted
$(J, \phi, f)$, for $L = 2, \ldots, 6$. Each system size shows three
columns sharing the axis (energies shifted by the ground state $E_0$,
in units of $J$): the exact CCM, the microscopic spectrum without
cross-talk correction (the naive column, the isolated-bond
offsets of Table~\ref{tab:operating_point} transplanted unchanged), and
the microscopic spectrum with correction (the corrected
column, the chain-recalibrated offsets of
Sec.~\ref{sec:edge_mode_scaling}). Every column shows the
lowest \nLevelsVal{} eigenstates (at $L = 2$,
all $3^2 = 9$ CCM states; at $L = 6$, the \nLevelsLsixVal{} returned by
the memory-sized GPU solve). As in Fig.~\ref{fig:ccm_spectrum}, color
marks the role in the gap structure: blue for the $q = 0$ ground state
and the bottom of the bulk band, red for the subgap $\Z_3$ edge doublet
(collapsing with $L$), gray for the higher bulk; line style marks
the charge sector ($q = 0$ solid, the degenerate $q = 1, 2$ levels
dotted). Reading the three columns across at fixed $L$ exposes the
per-level effect of the correction: the corrected and naive microscopic
spectra are nearly indistinguishable here except on the near-degenerate
edge doublet, where the uncanceled cross-talk of the naive column
is resolved cleanly only on the logarithmic scale of the inset. The
columns compress with $L$ as the finite-size bulk gap closes.
Inset: edge-mode splitting $\Delta_{\rm edge}$ versus $L$ on
semilogarithmic axes, the left axis in units of $J$ (as in the main
panel) and the right axis in kHz (the physical/noise scale), for the exact
CCM (black) and the microscopic ED with (purple circles) and without
(orange open squares) cross-talk correction. For the two microscopic
series, where the residual $\Z_3$ breaking splits the subgap doublet,
$\Delta_{\rm edge}$ is the gap from the ground state to the upper
of the two split levels (equivalently, the spread of the three lowest
levels); for the exact CCM the doublet is degenerate and the distinction
is moot. The corrected edge gap follows the
CCM's exponential collapse, the parafermion edge-mode signature, while
without correction the uncanceled inter-bond cross-talk arrests it; at
$L = 2$ the chain is a single bond, the two prescriptions coincide, and
the circle nests inside the square.}
\label{fig:microscopic_spectrum}
\end{figure*}

To test the bond-by-bond construction against the full problem, we
diagonalize the complete microscopic Hamiltonian Eq.~\eqref{eq:ryd} of an
$L$-cell chain ($5L - 2$ atoms, three per cell and two ancillas per
bond) and compare its low-energy spectrum with the bare $\Z_3$ CCM
Eq.~\eqref{eq:ccm} at the extracted $(J, \phi, f)$. The diagonalization
is run under both per-vertex detuning prescriptions: with the
isolated-bond offsets of Table~\ref{tab:operating_point} transplanted
bond by bond (no cross-talk correction) and with the offsets
recalibrated for the chain environment (the cross-talk correction of
Sec.~\ref{sec:edge_mode_scaling}); both are shown as the naive and
corrected microscopic columns beside the CCM in
Fig.~\ref{fig:microscopic_spectrum}.
In each case the low-lying eigenstates are obtained by a matrix-free
Lanczos iteration that never forms the $2^{5L-2} \times 2^{5L-2}$
Hamiltonian explicitly, reaching $L = 6$ ($28$ atoms, Hilbert
dimension $2^{28}$). We compute the lowest \nLevelsVal{} states for $L \le 5$, while at $L = 6$ memory constraints limit the calculation to the lowest \nLevelsLsixVal{} states.

Figure~\ref{fig:microscopic_spectrum} overlays the microscopic and CCM
spectra. Across the low-energy window the corrected levels [the
corrected column] coincide with the CCM to a worst case of
$\simeq \agreementMaxVal\kHz$
(below $J \simeq \Jval\kHz$) and the agreement covers the
bulk band structure, not merely the lowest triplet: the bond-by-bond
effective model reproduces the exact chain spectrum quantitatively.
Even without correction [the naive column] the bulk spectrum is
barely altered: the uncanceled cross-talk is a few-kHz effect, invisible
on this scale, and confined to the near-degenerate edge
triplet (Sec.~\ref{sec:edge_mode_scaling}). The eigenstates moreover
remain almost entirely within the one-excitation-per-cell subspace of
the cells. The ancilla occupations are left unconstrained, since the
Born--Oppenheimer ancillas are deliberately Rabi-dressed.
The leakage $1 - w_n$, where $w_n$ is the weight of eigenstate $n$
inside this subspace, grows only mildly with system size: over all
diagonalized chains, $L = 2, \ldots, 6$, every level retains
$w_n \ge \logicalWeightMinVal$, so leakage into the empty and
doubly excited cell sectors remains at the percent level. In the bulk, the
globally driven array is a faithful $\Z_3$ chiral clock model.

\subsection{Edge-mode scaling}
\label{sec:edge_mode_scaling}

The most stringent test is the edge physics. In the ordered phase the open CCM
carries Fendley's dressed approximate parafermion zero modes, and the lowest $\Z_3$
triplet collapses onto the ground state as
$\Delta_{\rm edge}(L) \propto e^{-L/\xi}$
[Sec.~\ref{sec:ccm_parafermions}, Fig.~\ref{fig:ccm_spectrum}]; a faithful
simulator must reproduce this collapse rather than merely the bulk. That the
operating point lies in this ordered phase is established independently in
Appendix~\ref{app:fidelity_susceptibility}, where the bulk phase boundary and
the $\Z_3$ clock order parameter both place $f/G = \fOverGval$ well inside the
ordered region under periodic and open boundaries alike.
For the exact CCM the $q = 1$ and $q = 2$ states are degenerate
($\Z_3$ makes the charge sectors sharp and complex conjugation maps
$q \to -q$), so $\Delta_{\rm edge} = E_{q=1}^{(0)} - E_{q=0}^{(0)}$ is
unambiguous. The microscopic chain realizes $\Z_3$ only approximately
(the residual $\Z_3$-breaking terms are not fully canceled), which
splits the pair; complex conjugation, exact here because the Rydberg
Hamiltonian is real and the chirality is purely geometric, keeps the
splitting symmetric about the doublet but cannot forbid it. We take
$\Delta_{\rm edge}$ as the gap from the ground state to the higher
of the two (equivalently, the spread of the three lowest levels),
since the threefold ground-state manifold re-forms only when this largest
splitting closes, so a residual gap to the upper state alone already
obstructs the degeneracy.
The edge-gap inset of Fig.~\ref{fig:microscopic_spectrum} shows
$\Delta_{\rm edge}$ against $L$ for
the exact CCM and for the microscopic ED of the full Rydberg chain, the
latter under two assignments of the per-vertex detuning offsets that
differ only in their treatment of the inter-bond cross-talk.

The offsets of Sec.~\ref{sec:symmetry_elimination_onebody} were derived
for an isolated bond. \emph{No cross-talk correction} means evaluating
$\delta\Delta_m^{(j)}$ from Eq.~\eqref{eq:detuning_offset} with the
isolated-bond building blocks $u_m^{\rm tot}, v_m^{\rm tot}$ of
Table~\ref{tab:operating_point} held fixed. This ignores the cross-talk
of the extended chain: each ancilla pair also feels the qutrits of the bonds
adjacent to its own, so the one-body energies it imprints are not those
of an isolated bond. \emph{Cross-talk correction} means recomputing the
offsets in the chain environment: the partial-mean prescription of
Eq.~\eqref{eq:um_vn_def} is applied to the Born--Oppenheimer energy of
the chain as a whole,
\begin{equation}
  \delta\Delta_m^{(c)}
  = \bigl\langle E^{\rm chain} \bigr\rangle_{m_c = m}
  - \bigl\langle E^{\rm chain} \bigr\rangle ,
  \label{eq:chain_mitigation}
\end{equation}
where $E^{\rm chain}(m_1, \ldots, m_L)$ generalizes the bond energy
Eq.~\eqref{eq:E_bond} (the joint ground-state energy of the $2(L-1)$
ancillas plus every direct qutrit--qutrit interaction, including
beyond-nearest-neighbor pairs) and
$\langle\,\cdot\,\rangle_{m_c = m}$ averages over the $3^{L-1}$
configurations of the remaining cells with cell $c$ held in state $m$;
subtracting the global mean keeps each cell's triple mean-zero. Each
cell's offsets then cancel the one-body field it feels at its actual
location in the chain rather than in an isolated bond. For
$L = 2$ the chain is a single bond and
Eq.~\eqref{eq:chain_mitigation} reduces to
Eq.~\eqref{eq:detuning_offset}, so the two prescriptions coincide by
construction, hence the nested markers at the leftmost point of the
inset. (The two-body aspect of the same
cross-talk is what the operating point itself was chosen to cancel,
Sec.~\ref{sec:operating_point}.)

The recalibration is numerically mild. At the operating point the
corrected offsets of a bulk cell are
$\bigl(\delta\Delta_0^{(c)},\, \delta\Delta_1^{(c)},\,
\delta\Delta_2^{(c)}\bigr) \simeq (\delDeltaChainZero,\,
\delDeltaChainOne,\, \delDeltaChainTwo)\kHz$, against the naive sum
$u_m^{\rm tot} + v_m^{\rm tot} \simeq (\delDeltaNaiveZero,\,
\delDeltaNaiveOne,\, \delDeltaNaiveTwo)\kHz$. These are nominal values
whose absolute scale depends on the input grids of
Sec.~\ref{sec:ryd_hamiltonian}; what is robust
is their difference (at most ${\simeq}\,\delDeltaCorrMax\kHz$
per vertex, and smaller on the boundary cells), which is evaluated at
fixed geometry, where the common-mode input sensitivity cancels. A
correction this slight nonetheless controls the edge physics: the
splitting it protects is exponentially small in $L$, so once the CCM
collapse passes below the scale of the uncanceled cross-talk (a few
kHz), a chain without correction can no longer follow it.

The edge-gap inset confirms this. With correction the
microscopic edge gap follows the CCM collapse: at the largest size we
diagonalize it has fallen to $\Delta_{\rm edge} \simeq
\edgeGapMicroLsix\kHz$ ($L = 6$, a $2^{28}$-dimensional full-space ED),
tracking the exact-CCM value $\simeq \edgeGapCCMLsix\kHz$. Without
correction the exponential gap decrease stops. In Fig.~\ref{fig:microscopic_spectrum}, the open squares plateau near $\Delta_{\rm edge} \simeq \edgeGapNaiveLsix\kHz$
at $L = 6$, twice the corrected value.

Nor does the correction demand a fresh calculation for every chain
length. The chain-recalibrated offsets converge rapidly both with $L$
and with the distance from the chain ends: the boundary triples are
$L$-independent to within ${\simeq}\,\boundaryLIndepMaxVal\kHz$ for
$L \ge 3$, and beyond
the cells adjacent to the boundary the interior triples settle to
a common bulk value. The convergence is sharp because a chain end is a
screened, local perturbation: it shifts its own terminal cell's offsets
substantially (the first- and last-cell triples of
Table~\ref{tab:operating_point} stand well clear of the bulk), yet the steep $1/r^6$ van der Waals
falloff confines that shift to a single cell, the adjacent cell already
departing from the bulk by at most ${\simeq}\,\adjCellDevMaxVal\kHz$.
This suggests a
\emph{universal} prescription:
the one fixed set of triples $\delta\Delta_m^{\rm first},
\delta\Delta_m^{\rm bulk}, \delta\Delta_m^{\rm last}$ collected in
Table~\ref{tab:operating_point}, applied to a chain of any length. The
universal offsets deviate from the exact per-$L$
recalibration by at most ${\simeq}\,\delDeltaUniDevMax\kHz$ per vertex,
and the resulting edge gap shifts by at most $\edgeUniDevMicroMax\kHz$
in the microscopic ED and $\edgeUniDevEffMax\kHz$ in the
chain effective model (both $L \le 6$), an order of magnitude below the
uncorrected cross-talk. A single set of detunings, calibrated once,
therefore corrects the cross-talk in chains of every length.

The correction is not exact: it cancels the one-body
cross-talk, but a residual two-body interior-bond coupling
$|h_{11}^{\rm tot}|/J \simeq \hOneOneChainPct\,\%$ remains, and a
nonzero residual must ultimately floor the splitting at a scale set by
$h_{11}^{\rm tot}$. That residual is small enough that no floor is visible
across the sizes reached here (the collapse tracks the ideal CCM
throughout), whereas without correction the larger uncanceled
cross-talk floors it within the same window. To the extent that
exact diagonalization can reach, the globally driven Rydberg chain
reproduces the parafermion edge-mode collapse of the $\Z_3$ chiral clock
model: the topological signature the construction set out to realize.

Realizing the construction on current hardware needs two ingredients
beyond a global drive. The per-vertex detunings of
Table~\ref{tab:operating_point} are per-atom fields, supplied on Aquila
by its local-detuning control, which is
an experimental capability that is available on demand~\cite{BraketAquila, QuEraLocalDetuning2024}. Nevertheless, the exact experimental implementations of the local detunings requires some attention. Throughout the paper, we write the target detuning of vertex $m$ as $\Delta_m=\Dtri+\delta\Delta_m$, where $\Dtri$ is the uniform cell detuning and $\delta\Delta_m$ is the vertex-dependent correction used to cancel cross-talk and the $\mathbb{Z}_3$-breaking single-body terms. Thus, in our notations the calculated corrections $\delta\Delta_m$ can have either sign.

On Aquila, the local-detuning amplitude is non-positive $\Dloc\le0$,
and the site-dependent mask satisfies $h_i\in[0,1]$~\cite{QuEraLocalDetuning2024,BraketAquila}.
Indexing all atoms, including the ancillas, by $i$, we write the
detunings as $\Delta_i=\Dglob+h_i\Dloc$, where $\Dglob$ is the uniform
global detuning. We choose $\Dglob=\max_i\Delta_i$ and
$\Dloc=\min_i\Delta_i-\max_i\Delta_i$.
The required mask values are then
\begin{equation}
\label{eq:transparency-mask}
h_i=\frac{\Delta_i-\Dglob}{\Dloc}
   =\frac{\Dglob-\Delta_i}{|\Dloc|}\in[0,1],
\end{equation}
with $h_i=0$ at the largest target detuning and $h_i=1$ at the
smallest. The mask thus represents detunings in the interval
$[\Dglob+\Dloc,\Dglob]$, including corrections of either sign relative
to $\Dtri$. If all target detunings are equal, the global field alone
sets their common value.

%% file: sections/06_state_preparation.tex
\section{State preparation protocols}
\label{sec:realization}

In this section, we present a conceptual overview of the experimental protocols for the simulation of the $\Z_3 $ CCM model. The technical details are provided in Appendix~\ref{app:quench_diagnostics}. First, we describe a protocol that adiabatically prepares the ground-state-manifold starting from the trivial all-atom ground state. While this is a standard route for quantum simulations with Rydberg atoms, in our case this protocol takes considerable time, $ T = 250 \us$, by far exceeding the operational-time window of the current hardware ($T_{\text{Aq}} = 4 \us$ for the Aquila quantum processor). Thus, we present this protocol for illustration purposes without claiming its present-day experimental feasibility. We then discuss another protocol that is significantly faster, $T = \qPrepTotal \us$, almost fitting the hardware limitations. There, we prepare a clock product state, again starting from the all-atoms ground state. While this is not an eigenstate of the $\Z_3 $ CCM Hamiltonian, it can be used for quench experiments. The main difficulty with this protocol is that it requires the local detuning mask to be time-dependent, $h_m = h_m(t)$. While this was shown to be experimentally realizable~\cite{Bornet2024, Xiang2026, Sun2026}, the time-dependent control over local detunings is still absent in the current commercially-available devices. Below, we refer to this operational regime as the \emph{dynamic-mask} regime, as opposed to the \emph{static-mask} that is used in the adiabatic ground-state manifold preparation protocol.

\subsection{Ground-state-manifold preparation}
\label{sec:state_preparation}
\label{sec:phase_diagram_readout}

Since we are interested in the edge mode of the $\Z_3$ CCM, we require an experimental protocol that can access this mode. The obvious way for that is to prepare the system in the ground state, or more specifically in the ground-state manifold. To achieve that, we start within the parameter regime of the Rydberg Hamiltonian $H_{\text{Ryd}}$ from Eq.~\eqref{eq:ryd}, in which the detunings have a large negative offset from their operating values, $\Delta_i = \Delta_i^{\text{op}}-\gsRealDmax\MHz$, and the drive is turned off, $\Omega = 0$. The Rydberg atoms are initialized in the all-atom ground state, which coincides with the ground state of $H_{\text{Ryd}}$. Then, we adiabatically change the detunings $\Delta_i$ and the driving frequency $\Omega$ to their operating-point values (rf. Sec.~\ref{sec:operating_point}). In our case, it is somewhat challenging due to the fact that we cannot independently control the clock field $f$ and interaction strength $J$ of the $\Z_3$ CCM model. The global drive generates both of them simultaneously, so changing $\Omega$ does not vary $f$ independently of $J$. 

Consequently, the adiabatic state preparation is a two-step protocol. \emph{First}, we turn on the drive from zero, $\Omega(0) = 0$,  to the operating point value $\Omega(T_1) \equiv \Omega^{\text{op}} = \Omegaval\MHz$. \emph{Second}, we sweep the detunings from being large and negative, $\Delta_{i}(T_1) = \Delta_i^{\text{op}} - \gsRealDmax\MHz$, to the operating point as well, $\Delta_i(T_2) = \Delta_i^{\text{op}}$. The detailed behavior of the global and local detunings, $\Delta_{\text{glob}}(t)$, $\Delta_{\text{loc}}(t)$, and the mask values $h_i(t)$ is specified in the Appendix~\ref{app:quench_diagnostics}.

The two segment durations $T_{1,2}$ are the only free parameters of the protocol, and
we fix them numerically. Namely, we lengthen both segments by a common factor
until the ground-manifold fidelity at $t = T_2$ exceeds $0.99$ for $L = 3$.
This yields $T_1 = \gsRealTon\us$ and $T_2 - T_1 = \gsRealTsweep\us$, i.e., a
total duration $T \equiv T_2 = \gsRealTotal\us$, for which the manifold
fidelity is $\gsRealManifoldLtwo$ ($L = 2$) and $\gsRealManifoldLthree$
($L = 3$). Such a long duration is dictated by adiabaticity: the gap
separating the forming ground triplet from the bulk falls to
$\gsRealGapSweepMinLtwo$--$\gsRealGapSweepMinLthree\kHz$ ($L = 2, 3$) near the
entry into the ordered phase, so that $T$ must be at least of the order of
the inverse of this gap.

However, $T = \gsRealTotal\us$ exceeds by nearly two orders of magnitude the
documented $\maxEvolTimeVal\us$ maximum programmed evolution
time~\cite{Wurtz2023}, which includes both the preparation and the measurement
hold. Therefore, the protocol establishes that the chosen controls suffice to
prepare the ordered ground manifold in the absence of noise, whereas an
experimental implementation requires faster schedules or a wider range of
accessible parameters.

\subsection{Clock product state preparation}
\label{sec:product_prep}
\label{sec:quench_dynamics}

\begin{figure}[!t]
\centering
\includegraphics[width=\columnwidth]{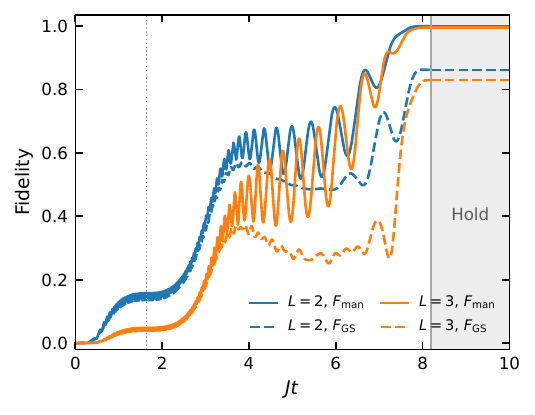}
\caption{%
Population in the lowest three eigenstates (solid) and the lowest eigenstate alone (dashed) during the global anneal, for $L=2$ (blue)
and $L=3$ (orange). The vertical dotted line separates the two steps of the protocol as described in Sec.~\ref{sec:state_preparation}; shading marks a subsequent hold at the operating point (see Table \ref{tab:operating_point}).}
\label{fig:sec7_fidelity}
\end{figure}

With the ground-state preparation not being feasible on current hardware, we suggest an alternative. Instead of preparing the system in its ground-state manifold, we prepare it in a product state, in which a specific Rydberg atom is excited in every triangular unit cell. This product state (which is not an eigenstate of $H_{\text{CCM}}$) then evolves under the simulated $\Z_3$ CCM Hamiltonian~\eqref{eq:ccm}, which corresponds to a quench experiment.

The preparation protocol consists of three steps: \emph{load}, \emph{dress}, and \emph{release}. At the start, the system is initiated again with all atoms in their ground states. During the \emph{load} step, the Rydberg atom corresponding to the chosen clock state in each cell is brought into resonance, while the remaining Rydberg atoms are kept at a large negative detuning, $\Delta=-\gsRealDmax\MHz$. We then apply a global $\pi$-pulse of duration $\tau_\pi=1/(2\Omega_{\rm op})=\qTauPi\us$, exciting the selected Rydberg atoms. During the \emph{dress} step, the excited vertices are pinned at a positive detuning of $+\gsRealDmax\MHz$, while the ancillas are brought into resonance over $\qTdressStar\us$. Finally, in the \emph{release} step, the cell detunings are ramped to the operating mask over $\qTrel\us$. As the other two vertices in each cell cross bare resonance during this ramp, their excitation is prevented by the blockade from the already excited vertex, since $\Utri\simeq\Utrival\MHz$ exceeds the relevant detuning scales. Together with the appropriate dressing of the ancillas, this protocol prepares the simulated $\Z_3$ CCM in the chosen computational-basis product state $\bigotimes_{i=1}^L\ket{k_i}$, where $k_i = 0,1,2 $ labels the local computational-basis states.

\begin{figure}[!t]
\centering
\includegraphics[width=\columnwidth]{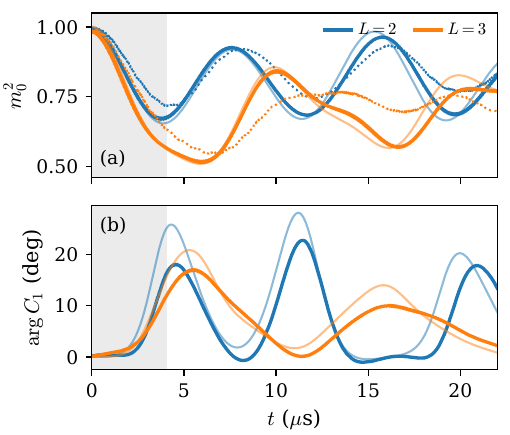}
\caption{%
Quench from the dressed homogeneous clock configuration at $L=2$ (blue)
and $L=3$ (orange), as described in Sec.~\ref{sec:product_prep}. (a)~Order parameter $m_0^2(t)$ evolution under the full microscopic Hamiltonian $H_{\text{Ryd}}$ (Eq.~\eqref{eq:ryd})
(thick) and under the exact idealized CCM Hamiltonian (Eq.~\eqref{eq:ccm}) (thin), with the $\qAuditRapidDress\us$ rapid-dressing
shown for comparison (dotted). (b)~Phase of the bond-correlator, $C_1(t)=\langle Z_1^\dagger Z_{2}\rangle$, masked where $|C_1|<0.05$.
Shading marks the first $\maxEvolTimeVal\us$, the maximum operating time window of the Aquila processor; the preparation time must be added when comparing with the total programmed-duration limit.
Microscopic observables use the zero extension defined in
Eq.~\eqref{eq:prep_observable_extension}.}
\label{fig:quench_dynamics}
\end{figure}

The full protocol takes $\qPrepTotal\us\simeq\qPrepOverJ/J$, a considerable improvement over $\gsRealTotal\us$ required for the adiabatic state preparation (cf. Sec.~\ref{sec:state_preparation}). Although this duration still exceeds the observational window of the Aquila quantum processor, $T_{\text{Aq}} = 4 \us$, it is sufficiently close to suggest that the protocol could become feasible with further advances in Rydberg-atom technology. The numerical simulations confirm the reliability of the protocol, yielding preparation fidelities of $\qFprepLtwo$ and $\qFprepLthree$ for $L=2$ and $L=3$, respectively.

Once the preparation is complete, the system is evolved under the operating Hamiltonian $H_{\rm op}$. After a fixed evolution time, we measure the system in the clock basis by detecting the excitation states of the Rydberg atoms. From these measurements, we extract the squared magnetization $m_0^2(t)$ and the nearest-neighbor correlator $C_j(t)=\langle Z_j^\dagger Z_{j+1}\rangle$. Both observables are diagonal in the clock basis and can therefore be calculated directly from the measurement outcomes. While the squared magnetization characterizes the system globally, the phase of $C_j(t)$ provides a probe of chiral dynamics. In the absence of chirality, this phase would remain zero for all times.

In order to check how well the microscopic Rydberg system reproduces the $\Z_3$ CCM behavior, we perform numerical simulations and compare the dynamics of the Rydberg-simulated and exact $\Z_3$ CCM Hamiltonians. Figure~\ref{fig:quench_dynamics} shows good agreement between the two through the first few
oscillations. During the first $4\us$ of evolution, the maximum absolute discrepancy in the squared magnetization remains small. At longer times, the discrepancy first exceeds $5\%$ at $t^*\simeq\qTstarLtwo\us$ and $\qTstarLthree\us$ for $L=2$ and $L=3$, respectively. Similar timescales are obtained when starting from the ideal dressed clock state, indicating that the deviations cannot be attributed solely to imperfections in the initial-state preparation. They originate from a combination of finite ancilla response, corrections to the dressed hopping, and leakage from the logical subspace. Finally, the $4\us$ evolution time must be added to the $\qPrepTotal\us$ preparation time, bringing the total protocol duration even further beyond the current hardware limit. Since these results are obtained from noiseless simulations, a quantitative assessment of experimental performance will additionally require accounting for noise and finite control precision.

%% file: sections/07_conclusions.tex
\section{Conclusions}
\label{sec:conclusions}

We have shown that a globally driven Rydberg-atom array can serve as a quantitative quantum simulator of the $\Z_3$ chiral clock model (CCM), Eq.~\eqref{eq:ccm}. Each clock degree of freedom is encoded in the single-excitation manifold of a triangular cell consisting of three Rydberg atoms. The transverse field $f$ is generated by virtual transitions out of this manifold induced by the global Rabi drive. As a single-cell quantity, it is independent of the inter-cell couplings [Eq.~\eqref{eq:f_pert}]. On the other hand, the van der Waals interaction between the cells supplemented with the ancilla-mediated interaction is responsible for the chiral $\Z_3$-symmetric nearest-neighbor interaction. The chiral nearest-neighbor interaction, on the other hand, arises from the van der Waals interactions between cells, supplemented by ancilla-mediated interactions. The cell geometry is responsible for the chirality, while ancillas remove the $\Z_3$-symmetry-breaking terms.

The operating point is chosen to be compatible with the limitations of present-day neutral-atom hardware. At this point,  the array simulates the effective $\Z_3$ CCM with parameters $J\simeq\Jval\kHz$, $\phi\simeq\phival^\circ$, and $f/G\simeq\fOverGval$. The residual two-body $\Z_3$-symmetry-breaking term is suppressed to $\hOneOneChainPct\,\%$ of $J$. This operating point lies well within the ordered phase, whose boundary we independently located at $\fc/G\simeq\fcFidOverG$ (Appendix~\ref{app:fidelity_susceptibility}).

We validated the proposed realization of the CCM by comparing the low-energy spectrum of the full microscopic Hamiltonian with that of the effective model using exact diagonalization for chains of up to $28$ atoms ($L=6$). The spectra agree within $\agreementMaxVal\kHz$, while the corresponding eigenstates retain a logical-subspace weight of at least $\logicalWeightMinVal$. Moreover, the microscopic model quantitatively reproduces the exponential closing of the edge gap, $\Delta_{\rm edge}\propto e^{-L/\xi}$, characteristic of parafermionic edge modes. 

We also investigated state-preparation and dynamical protocols for the microscopic Rydberg array (Sec.~\ref{sec:realization}). First, we developed an adiabatic protocol that prepares the ground-state manifold with high fidelity, although its duration of approximately $250\us$ makes it impractical on the commercial hardware considered here. We then demonstrated a faster protocol for preparing computational-basis product states, whose subsequent dynamics agree well with the $\Z_3$ CCM. Although this protocol also exceeds the time limits of the commercial quantum processor, the longer observation windows available in dedicated laboratory setups should be sufficient for its experimental realization, which we plan to pursue in the future work.

%% file: appendices.tex
\appendix

\section{Leading-order analytics for the direct interaction}
\label{app:direct_analytics}

This appendix derives the closed-form leading-order expressions for
the Fourier coefficients $h_{pq}^{\rm dir}$ used in
Sec.~\ref{sec:direct_interactions} to make the structural claims of
the direct-interaction analysis explicit. The small parameter is
$\eta \equiv \rho / R = a / (R \sqrt{3})$, with $\rho$ the
triangle's circumradius and $R$ the inter-cell separation. We work
in the conventions of Sec.~\ref{sec:direct_interactions}: cell
centers on the bond axis at separation $R$ with both triangles
rotated by the common angle $\alpha$.

\subsection{Inter-cell distances}

Vertex $m$ of cell $j$ sits at 
\[
\mathbf{r}_{j, m} = \rho(\cos(\alpha
+ 2m\pi/3), \sin(\alpha + 2m\pi/3)),
\]
and vertex $n$ of cell $j+1$ at
\[
\mathbf{r}_{j+1, n} = (R, 0) + \rho(\cos(\alpha + 2n\pi/3),
\sin(\alpha + 2n\pi/3)).
\] 
Direct computation gives
\begin{equation}
  d_{mn}^2
    = R^2 - 4 R \rho \, s_{mn}
    + 4 \rho^2 \sin^2\tfrac{(n-m)\pi}{3},
  \label{eq:dmn_squared}
\end{equation}
where the antisymmetric (under $m \leftrightarrow n$) angular factor
\begin{equation}
\begin{aligned}
  s_{mn}
    & \equiv \sin(\alpha + \tfrac{(m+n)\pi}{3})
            \sin(\tfrac{(n-m)\pi}{3}) \\
    &= \tfrac{1}{2} \bigl[\cos(\alpha + \tfrac{2m\pi}{3})
                       - \cos(\alpha + \tfrac{2n\pi}{3})\bigr]
\end{aligned}
  \label{eq:smn}
\end{equation}
factorizes into single-vertex pieces, the key simplification that
makes the Fourier sums below tractable.

At $\alpha = 0$, the configuration has a mirror symmetry about the
bond axis ($m \to -m \bmod 3$), and the nine $d_{mn}$ collapse to
four distinct values:
\begin{equation}
\begin{aligned}
  d_R &= R
    && \text{for } m = n, \\
  d_0 &= \sqrt{R^2 + 3 \rho^2}
    && \text{for } (m,n) \in \{(1,2), (2,1)\}, \\
  d_- &= \sqrt{R^2 - 3 R \rho + 3 \rho^2}
    && \text{for } (m,n) \in \{(0,1), (0,2)\}, \\
  d_+ &= \sqrt{R^2 + 3 R \rho + 3 \rho^2}
    && \text{for } (m,n) \in \{(1,0), (2,0)\}.
\end{aligned}
  \label{eq:four_distances}
\end{equation}
For generic $\alpha$ the mirror is broken and the six off-diagonal
distances become distinct, seven distinct values in all, the three
same-vertex separations remaining $d_{mm} = R$ for every $\alpha$
(immediate from Eq.~\eqref{eq:dmn_squared}, where $s_{mm} = 0$).

\subsection{Expansion of \texorpdfstring{$V_{mn}^{\rm dir}$}{V\_mn\^dir} in \texorpdfstring{$\eta$}{eta}}

Writing $d_{mn}^2 / R^2 = 1 + x_{mn}$ with
$x_{mn} = -4 \eta s_{mn} + 4 \eta^2 \sin^2((n-m)\pi/3)$ and
expanding $(1 + x)^{-3}$:
\begin{equation}
\begin{split}
  & \frac{V_{mn}^{\rm dir}}{V_0}
  = 1 + 12 \eta\, s_{mn}
  + \eta^2 \bigl[96\, s_{mn}^2 - 12 \sin^2\tfrac{(n-m)\pi}{3}\bigr] \\
  &\quad
  + \eta^3 \bigl[640\, s_{mn}^3 - 192\, s_{mn} \sin^2\tfrac{(n-m)\pi}{3}\bigr]
  + O(\eta^4),
\end{split}
  \label{eq:V_expansion}
\end{equation}
with $V_0 = \Cvi / R^6$ the bond-axis interaction.

\subsection{Closed-form \texorpdfstring{$h_{pq}^{\rm dir}$}{h\_pq\^dir} through \texorpdfstring{$O(\eta^3)$}{O(eta\^3)}}

Inserting Eq.~\eqref{eq:V_expansion} into
$h_{pq}^{\rm dir} = (1/9) \sum_{m,n} V_{mn}^{\rm dir}\, \om^{-pm - qn}$
reduces the calculation to elementary $\Z_3$ Fourier sums. The
factored form of $s_{mn}$ in Eq.~\eqref{eq:smn} guarantees that each
power $s_{mn}^j$, multiplied by $\om^{-pm - qn}$, decomposes into
products of single-index sums of the form
\begin{equation}
  T_k(\alpha) \equiv \sum_{m=0}^{2} \cos(\alpha + \tfrac{2m\pi}{3})\, \om^{-km}
    = \frac{3}{2} \sum_{m=\pm1} e^{i m \alpha}\, \delta_{k,m},
\end{equation}
where the Kronecker delta is understood mod~3, and all other $T_k$ vanish via $\sum_m
\om^{km} = 3 \delta_{k, 0}$. Carrying the algebra through
$O(\eta^3)$ for one representative of each $\Z_3$ category yields,
with a uniform $O(\eta^4 V_0)$ remainder in every entry:
\begin{equation}
\begin{aligned}
  h_{00}^{\rm dir} &= V_0 \bigl(1 + 18\, \eta^2\bigr), \\
  h_{10}^{\rm dir} &= V_0 \bigl(3 \eta\, e^{i\alpha}
                       + 6\, \eta^2 e^{-i 2\alpha}
                       + 54\, \eta^3 e^{i\alpha}\bigr), \\
  h_{01}^{\rm dir} &= V_0 \bigl(-3 \eta\, e^{i\alpha}
                       + 6\, \eta^2 e^{-i 2\alpha}
                       - 54\, \eta^3 e^{i\alpha}\bigr), \\
  h_{11}^{\rm dir} &= - 12\, \eta^2 V_0\, e^{i 2\alpha}, \\
  h_{12}^{\rm dir} &= - 9\, \eta^2 V_0 \;+\; 60\, i\, \eta^3 V_0\, \sin 3\alpha.
\end{aligned}
  \label{eq:hpq_LO_appendix}
\end{equation}
The two entries that visibly terminate earlier, $h_{00}^{\rm dir}$ and
$h_{11}^{\rm dir}$, do so because the intervening $\Z_3$ Fourier sums
vanish identically, each having no $O(\eta)$ and no $O(\eta^3)$ part.
The remaining four entries follow from Hermiticity,
$h_{p,q}^{{\rm dir}\,\ast} = h_{-p,-q}^{\rm dir}$.

The structural pattern of Eq.~\eqref{eq:hpq_LO_appendix} is the
content used in Sec.~\ref{sec:direct_interactions}: one-body
$\Z_3$-breaking enters at $O(\eta)$, two-body $h_{11}^{\rm dir}$ and
the achiral part $\mathrm{Re}\, h_{12}^{\rm dir}$ enter at the same
order $O(\eta^2)$, and the chirality $\mathrm{Im}\, h_{12}^{\rm dir}
\propto \sin 3\alpha$ enters at $O(\eta^3)$, vanishing at the
achiral angles $\alpha = n\pi/3$.

\section{Fidelity susceptibility and phase-boundary determination}
\label{app:fidelity_susceptibility}

This appendix locates the bulk ordered--disordered boundary of the
$\Z_3$ chiral clock model~\eqref{eq:ccm} at the operating angle
$\phi = \phival^\circ$ and places the operating point firmly inside the
ordered (topological) phase. The primary diagnostic is the ground-state
\emph{fidelity susceptibility}
$\chiF$~\cite{Zanardi2006,You2007,Gu2010}, a purely geometric measure
of how fast the ground state reorganizes as the control field $f/G$ is
swept, which needs no \emph{a priori} order parameter. It peaks sharply
at the transition and grows super-extensively with system size, so a
finite-size-scaling collapse pins the critical ratio and the
correlation-length exponent simultaneously. The calculation refines the
boundary studied in
Sec.~\ref{sec:ccm_control}~\cite{Samajdar2018,Whitsitt2018}. We then
read off the phase directly from the squared $\Z_3$ clock order
parameter, whose finite-size scaling settles the ordered-versus-critical
question that $\chiF$ alone (a response function, sensitive to the gap
rather than to symmetry breaking) does not by itself decide; the two
diagnostics together place the operating point well within the ordered
phase that hosts the parafermion edge modes of
Sec.~\ref{sec:ccm_parafermions}.

\subsection{Fidelity susceptibility as an order-parameter-free
criticality probe}
\label{app:fs_definition}

For two ground states of $H_{\rm CCM}$ at nearby fields, the fidelity
is the modulus of their overlap,
\begin{equation}
  F(f, f{+}\delta)
    = \bigl|\langle \psi_0(f) \,|\, \psi_0(f{+}\delta)\rangle\bigr|,
  \label{eq:fidelity_def}
\end{equation}
where $\ket{\psi_0(f)}$ is the ground state at transverse field $f$ and
$\delta$ a small increment (we use $\delta/J = 10^{-4}$). Because the
overlap is stationary at $\delta = 0$, the leading departure from unity
is quadratic, and the fidelity susceptibility is defined as that
$1/\delta^2$ response,
\begin{equation}
  \chiF(f)
    = \lim_{\delta \to 0}
      \frac{1 - F(f, f{+}\delta)^2}{\delta^2}.
  \label{eq:chiF_def}
\end{equation}
Standard second-order perturbation theory in $\delta$ recasts this in
spectral form~\cite{You2007,Gu2010},
\begin{equation}
  \chiF(f)
    = \sum_{n > 0}
      \frac{\bigl|\langle n |\, \partial_f H_{\rm CCM}\, | 0\rangle\bigr|^2}
           {\bigl(E_n - E_0\bigr)^2},
  \label{eq:chiF_spectral}
\end{equation}
where $\ket{n}$ and $E_n$ are the eigenstates and eigenvalues of
$H_{\rm CCM}$ at field $f$ and $\partial_f H_{\rm CCM} = -\sum_j (X_j +
X_j^\dagger)$ is the field operator. Equation~\eqref{eq:chiF_spectral}
makes the mechanism transparent: $\chiF$ has no reference to any local
order parameter, yet it diverges precisely where the gap $E_1 - E_0$
closes and the ground state turns over fastest, the quantum critical
point. Its low-lying contributions are weighted by the inverse-square
gap, so as the chain length $L$ grows the peak sharpens and becomes
super-extensive: at a continuous transition with correlation-length
exponent $\nu$ it obeys the finite-size scaling
form~\cite{Albuquerque2010,Gu2010}
\begin{equation}
  \chiF^{\max}(L) \sim L^{2/\nu},
  \qquad
  \frac{\chiF(f, L)}{L^{2/\nu}}
    = g\!\left(L^{1/\nu}\,\frac{f - \fc}{J}\right),
  \label{eq:chiF_fss}
\end{equation}
with $g$ a universal scaling function. Note that $\chiF$ carries units
of $J^{-2}$ (it is a second derivative with respect to a field of
dimension $J$); throughout we report the dimensionless combination
$\chiF\, J^2$, equivalently $\chiF$ measured in units $J = 1$. The
exponent ratio at the chiral transition turns out to exceed $2$
(see below), so $\chiF/L^2$ does not collapse and the naive
extensive rescaling fails; it is exactly this failure that signals the
nontrivial exponent.

\subsection{Method}
\label{app:fs_method}

We obtain $\ket{\psi_0(f)}$ by exact diagonalization of
$H_{\rm CCM}$~\eqref{eq:ccm} at the operating angle $\phi =
\phival^\circ$, sweeping $f/G$ across the transition. The
diagonalization is carried out in
the fixed $\Z_3$ charge sector $q = 0$ of the global symmetry $Q =
\prod_j X_j$ (eigenvalue $\om^q$). This is essential: in the ordered
phase the symmetry-broken ground states occupy the three distinct
charge sectors $q \in \{0, 1, 2\}$, so a global, unprojected ground
state would jump between sectors and the overlap~\eqref{eq:fidelity_def}
would be contaminated by cross-sector matrix elements that vanish by
symmetry. Taking both $\ket{\psi_0(f)}$ and $\ket{\psi_0(f{+}\delta)}$
within $q = 0$ tracks a single smooth branch and yields the bulk
response. A cross-sector check at $L = \LminFid$ confirms that $q = 0$
in fact holds the global ground state on both sides of the transition,
so the projected branch coincides with the true ground state
throughout. We evaluate $\chiF$ from the overlap
definition~\eqref{eq:chiF_def} and cross-validate against the spectral
sum~\eqref{eq:chiF_spectral}; the two agree to a relative difference of
order $10^{-6}$.

We treat both boundary conditions, and the accessible chain lengths
differ between them. With periodic boundaries the chain also has
translation symmetry, so we diagonalize in the zero-momentum, $q = 0$
sector and reach $L = \LminFid$ through $\LmaxPbcFid$ (the two largest,
$L = 15$ and $\LmaxPbcFid$, via this translation-reduced basis). We
restrict the periodic lengths entering the scaling analysis to the
multiples of three between
$\LminFid$ and $\LmaxPbcFid$: when $L$ is not divisible by three
the periodic wrap is incommensurate with the $\Z_3$ period-three
order, a seam defect that splits the susceptibility peak into three
$L \bmod 3$ branches and biases the apparent critical field (the
incommensurate lengths are computed within the charge-sector range and
exhibited in Fig.~\ref{fig:fidelity_peak_convergence}), whereas
the commensurate lengths form a single clean finite-size sequence.
Open boundaries break translation invariance, leaving only the charge
sector, so there we stop at $L = \LmaxFid$; with no periodic wrap there
is no seam defect, so the open chain additionally keeps the
off-multiples $L = \LminFid, 8, 9, 10, \LmaxFid$ for denser finite-size
coverage of the boundary diagnostics. Periodic boundaries (PBC)
probe the clean bulk universality and furnish the headline estimate;
open boundaries (OBC) are retained only as a diagnostic, since the
parafermion edge modes of Sec.~\ref{sec:ccm_parafermions} add a
boundary contribution to $\chiF$ that contaminates the finite-size
scaling. Because $\chiF$ is weighted by the inverse-square global gap
[Eq.~\eqref{eq:chiF_spectral}], and the open ends depress that gap's
minimum below the bulk critical field, the OBC peak is displaced to
smaller $f/G$ at finite size, a boundary-shifted response feature, not
the phase boundary, as we make quantitative below.

\subsection{Results}
\label{app:fs_results}

\begin{figure}[tb]
\centering
\includegraphics[width=\columnwidth]{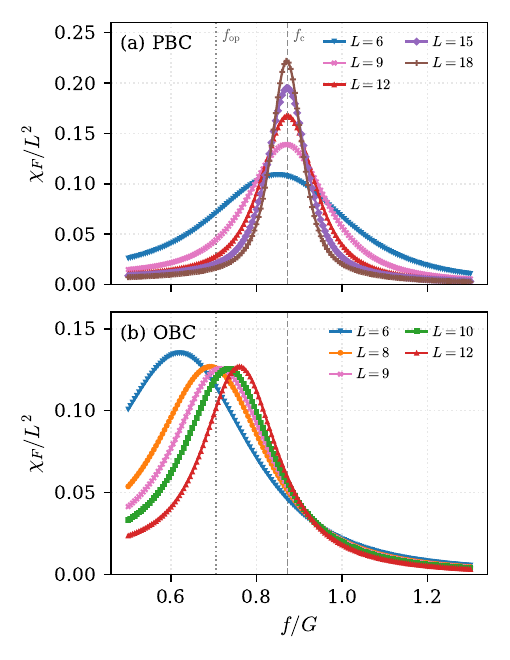}
\caption{%
Ground-state fidelity susceptibility $\chiF/L^2$ versus $f/G$ at the
operating angle $\phi = \phival^\circ$, one curve per chain length
($L = \LminFid$--$\LmaxPbcFid$ for the periodic panel, $\LminFid$--$\LmaxFid$
for the open panel), in units $J = 1$ (so the plotted quantity is
$\chiF\, J^2/L^2$).
(a)~Periodic boundaries (headline): the peaks sharpen and grow
with $L$ rather than collapsing under the extensive $L^2$ rescaling,
the signature of the super-extensive exponent $2/\nu = \twoOverNuFid
> 2$, and sit near the critical field. (b)~Open boundaries
(diagnostic): the peaks are lower and sit well below the bulk
transition, a boundary-shifted response, not bulk criticality.
The dotted vertical guide marks the operating field $f/G =
\fOverGval$ and the dashed guide the periodic critical field
$\fc/G = \fcFidOverG$.}
\label{fig:fidelity_susceptibility}
\end{figure}

Figure~\ref{fig:fidelity_susceptibility} shows $\chiF/L^2$ versus $f/G$
for both boundary conditions. In the periodic case
[Fig.~\ref{fig:fidelity_susceptibility}(a)] the peaks sharpen
and grow with $L$ as the chain is lengthened from $L =
\LminFid$ to $L = \LmaxPbcFid$, rather than collapsing onto a common
curve (the periodic peak height $\chiF^{\max}\,J^2$ reaches $\chiFmaxLmaxPbc$
at $L = \LmaxPbcFid$). This is the visual signature of
$2/\nu > 2$ anticipated below Eq.~\eqref{eq:chiF_fss}: the naive
extensive rescaling by $L^2$ is insufficient, which already implies a
nontrivial exponent. The peaks sit just below the dashed critical guide
and far above the operating field (dotted guide). The open-boundary
data [Fig.~\ref{fig:fidelity_susceptibility}(b)] behave qualitatively
differently: the peaks are lower and sit well below the bulk
transition because the open ends depress the
minimum of the global gap (the very denominator of
$\chiF$~\eqref{eq:chiF_spectral}) below the bulk critical field. The
displaced OBC peak is thus a boundary-shifted finite-size response
feature, not the phase boundary: its leftward position at these
sizes is a property of the boundary-depressed gap and carries no
implication that the bulk has left the ordered phase. The location of
the boundary is fixed instead by the PBC collapse below and,
independently, by the order parameter of
Sec.~\ref{app:fs_order_parameter}. That the two
geometries still disagree at $L = \LmaxFid$ is expected rather than a
convergence failure: the susceptibility peak sits at the transition, where
the correlation length is itself of order $L$, so an open chain never has a
boundary-insensitive interior at its own critical point; the two
agree only in the gapped flanks, where the correlation length is short.
With a parafermion localization length of only ${\sim}\,\xiTopo$ sites
(Sec.~\ref{sec:ccm_parafermions}), a substantial part of an $L = \LmaxFid$
chain lies within an edge region, and only the periodic geometry removes
the boundary outright and exposes the bulk exponent at the sizes reached
here.

\begin{figure}[tb]
\centering
\includegraphics[width=\columnwidth]{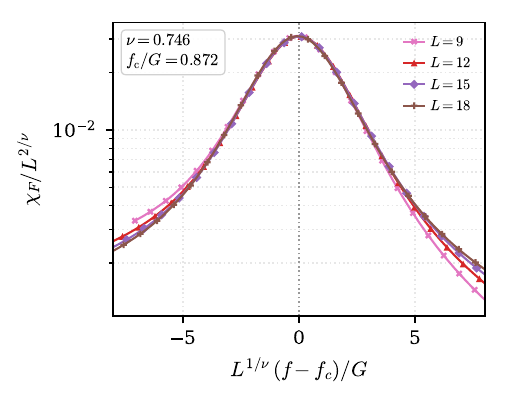}
\caption{%
Finite-size data collapse of the periodic-chain fidelity
susceptibility: $\chiF/L^{2/\nu}$ (logarithmic ordinate) versus the
scaling variable $L^{1/\nu}(f - \fc)/G$ for the four periodic sizes
$L = \LminFidFit$ to $\LmaxPbcFid$ (the lengths divisible by three that
enter the fit). The curves fall onto a single universal master curve,
fixing $\nu = \nuFid$ and $\fc/G = \fcFidOverG$ (collapse residual of
order $10^{-7}$); the dotted vertical guide marks the critical point
$L^{1/\nu}(f - \fc) = 0$. The exponent $\nu$ and critical field $\fc$ are
read from the collapse, not assumed; the smallest size $L = \LminFid$,
which carries the largest corrections-to-scaling, is excluded from the
fit and omitted here.}
\label{fig:fidelity_collapse}
\end{figure}

Rescaling the periodic data collapses the four chain lengths $L \in \{9,12,15,18\}$ onto a common curve. The smallest size, $L = \LminFid$, is excluded to suppress its larger corrections to scaling. We determine $(\nu,\fc)$ by locally minimizing a quadratic measure of the spread between the interpolated curves $\chiF/L^{2/\nu}$, initialized from the peak-scaling estimates. The nominal fit uses linear interpolation on 200 uniformly spaced points in $|L^{1/\nu}(f-\fc)/J| \leq 4$; the horizontal axis in Fig.~\ref{fig:fidelity_collapse} instead uses normalization by $G$. We obtain
\begin{equation}
\begin{aligned}
    \nu           &= \nuFid, \\
    \frac{\fc}{J} &= \fcFidOverJ, \\
    \frac{\fc}{G} &= \fcFidOverG.
  \end{aligned}
  \label{eq:collapse_result}
\end{equation}

\begin{figure*}[tb]
\centering
\includegraphics[width=\textwidth]{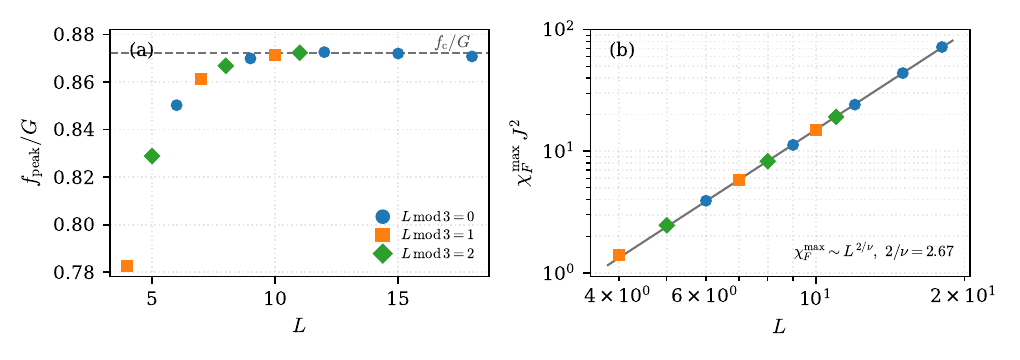}
\caption{%
Convergence of the periodic-chain fidelity-susceptibility peak to the bulk
critical field, resolved by the $L \bmod 3$ parity. (a)~The peak location
$f_{\rm peak}(L)/G$ versus $L$ for every chain length, colored by $L \bmod 3$:
for $L$ not divisible by three the periodic wrap is incommensurate with the
$\Z_3$ period-three order, so the finite-size pseudo-critical field sits on a
parity-dependent branch. All three branches heal upward and converge to the
bulk critical field $\fc/G = \fcFidOverG$ (dashed, the periodic data-collapse
value); the $L \bmod 3 = 0$ branch (the lengths divisible by three) is the clean
one carried into the collapse, and its peak positions give the peak-position
estimator $\fc/G \approx \fcFidPeakOverG$. Charge-sector ED covers all parities to
$L = 12$; the $L \bmod 3 = 0$ branch continues to $L = \LmaxPbcFid$ via the
symmetry-reduced ED. (b)~The peak height $\chiF^{\max}\,J^2$ versus $L$ on
log--log axes follows the super-extensive power law $\chiF^{\max} \sim L^{2/\nu}$
with $2/\nu = \twoOverNuFidPeak$, essentially independent of parity; the line is the
$L \bmod 3 = 0$ peak-scaling fit.}
\label{fig:fidelity_peak_convergence}
\end{figure*}

The quadratic error achieved at the values of Eq.~\eqref{eq:collapse_result} is of order $10^{-7}$.  The uncertainties are the maximum deviations from the nominal fit upon omitting one size at a time, varying the window half-width from two to six, changing the interpolation scheme, and checking grid and optimizer stability. They quantify systematic fit sensitivity for the available sizes, rather than statistical confidence intervals. The uncertainties in $\fc/J$ and $\fc/G$ are fully correlated because $G/J=|\sin 3\phi|$ (cf. Eq.~\eqref{eq:G_def}) is held fixed.
Two further periodic estimators corroborate this. First, the scaling of
the peak heights alone, $\chiF^{\max}(L) \sim L^{2/\nu}$, gives $\nu =
\nuFidPeak$ (an excellent power-law fit), so the two routes agree on
$\nu$ to better than a percent, i.e., $2/\nu \approx \twoOverNuFid$.
Second, the peak positions converge to the same critical field.
Figure~\ref{fig:fidelity_peak_convergence} plots $f_{\rm peak}(L)/G$ for
every chain length, resolved by the $L \bmod 3$ parity that controls the
commensuration of the periodic wrap with the $\Z_3$ period-three order:
the three branches all heal upward to the bulk field, and the clean
$L \bmod 3 = 0$ branch yields a peak-position estimate $\fc/G \approx
\fcFidPeakOverG$, consistent with the collapse value $\fcFidOverG$. The
parity splitting visible at small $L$ is exactly why the collapse is
restricted to $L$ divisible by three. The exponent we obtain,
$\nu \approx \nuFid$, is consistent with lattice
density-matrix-renormalization-group estimates for the direct $\Z_3$
chiral transition at comparable chiral angles,
$\nu \approx 0.72$--$0.76$~\cite{Samajdar2018}; field-theoretic and
Bose-gas treatments report a somewhat smaller exponent with a
leading-order field-theory estimate $\nu \simeq 0.60$ and numerical
values approaching $\nu \simeq 0.71$ over the couplings studied~\cite{Whitsitt2018}.
The critical fields
can likewise be converted from their convention $f + J = 1$~\cite{Samajdar2018} to the
fixed $J$ used here. Interpolating their two nearest
tabulated chiral angles to our $\phi = 25.02^{\circ}$ gives
$f_c/G \simeq 0.86$, within about $2\%$ of our value
$f_c/G = 0.872$. The open-boundary collapse
instead returns an apparent $\nu \approx 1$ with peaks that drift
by tens of percent across our $L$ range and a collapse residual roughly
an order of magnitude worse than PBC; we therefore quote only the periodic
result and treat OBC as an edge-contaminated diagnostic.

\begin{figure}[tb]
\centering
\includegraphics[width=\columnwidth]{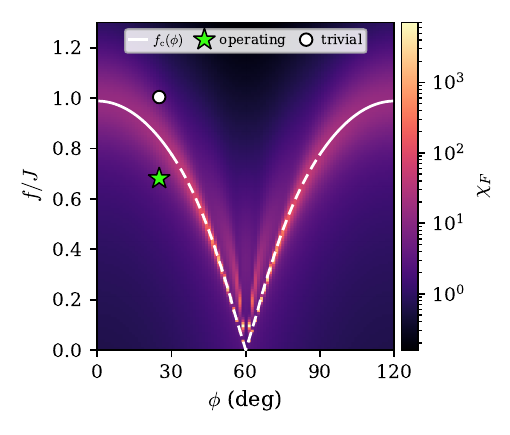}
\caption{%
Fidelity susceptibility $\chiF$ (periodic, $L = \phaseMapL$, logarithmic color
scale, units $J = 1$) over the $(\phi, f/J)$ plane. The computed
half-domain $\phi \in (0, 60^\circ]$ is mirrored through the
reflection symmetry $\chiF(\phi) = \chiF(120^\circ - \phi)$ to display
the full $V$-shaped boundary. The white curve is the critical locus
$\fc(\phi)$ where $\chiF$ ridges, separating the ordered phase (below)
from the disordered phase (above); it is severed near $\phi =
60^\circ$, where $G = J|\sin 3\phi| \to 0$ and the peak is no longer
resolved. The locus is solid for $\phi \le 30^\circ$ (mirrored,
$\phi \ge 90^\circ$), where the numerics find a single, direct chiral
transition~\cite{Zhuang2015,Samajdar2018}, and dashed at intermediate angles,
where the ridge is a finite-size crossover estimate: beyond a
model-dependent Lifshitz point~\cite{Chepiga2019,Nyckees2021}, a narrow
incommensurate (floating) phase intervenes near the
$\phi = 60^\circ$ edge~\cite{Zhuang2015}, below the resolution of
$L = \phaseMapL$. The green star is the operating point ($\phi =
\phival^\circ$, $f/J = \fOpFidOverJ$, ordered side) and the white
circle the equidistant trivial reference ($f/J = \fTrivFidOverJ$,
disordered side). The order-parameter map over the same plane is
Fig.~\ref{fig:m2_phase_diagram} (Sec.~\ref{sec:ccm_order_parameter}).}
\label{fig:fidelity_phase_diagram}
\end{figure}

Sweeping the chiral angle places the operating point in context.
Figure~\ref{fig:fidelity_phase_diagram} maps $\chiF$ (periodic,
$L = \phaseMapL$) over the $(\phi, f/J)$ plane on a logarithmic color scale,
the response-function companion of the main-text order-parameter map
(Fig.~\ref{fig:m2_phase_diagram}): both are read from the same
symmetry-reduced sweep, but where $m_k^2$ crosses over smoothly at finite
size, $\chiF$ ridges sharply, and it is this ridge that defines the
critical locus drawn on both maps. The
half-domain $\phi \in (0, 60^\circ]$ is mirrored through the
reflection symmetry $\chiF(\phi) = \chiF(120^\circ - \phi)$ to cover
the full $V$-shaped boundary. The ridge of $\chiF$ traces the critical
locus $\fc(\phi)$ (white curve), which separates the ordered phase
below from the disordered phase above and is severed near $\phi =
60^\circ$, where $G = J|\sin 3\phi| \to 0$, the gap structure degenerates,
and the peak is no longer resolved. The locus is drawn solid only over the
window where the numerics find a single, direct ordered--disordered
transition, $\phi \le 30^\circ$ (and its gauge mirror
$\phi \ge 90^\circ$)~\cite{Zhuang2015,Samajdar2018}; at intermediate angles
(dashed) the single $\chiF$ ridge is a finite-size crossover estimate.
In the thermodynamic limit a narrow incommensurate (floating) phase, bounded
by Pokrovsky--Talapov and Kosterlitz--Thouless lines, intervenes near the
$\phi = 60^\circ$ edge~\cite{Zhuang2015,Howes1983}, below the resolution of
these system sizes; the Lifshitz point beyond which it opens is
model-dependent and not sharply
determined~\cite{Chepiga2019,Nyckees2021}. None of this affects the
operating point, which sits deep in the ordered phase
(Sec.~\ref{app:fs_order_parameter}), far below the transition at its
angle: whether that distant melting is a single direct transition or
passes through a narrow floating sliver is immaterial to the parafermion
physics realized here. At the operating angle the locus
gives $\fc/G = \fcFidPhaseOverG$ from the $L = \phaseMapL$ heatmap, consistent
with the extrapolated periodic value [Eq.~\eqref{eq:collapse_result}]. The
operating point (green star) lies at $f/G = \fOverGval$, i.e.,
$f/J = \fOpFidOverJ$, well below $\fc/J = \fcFidOverJ$ in the ordered
(topological) phase; the equidistant trivial reference used in
Sec.~\ref{sec:ccm_control} (white circle), reflected through $\fc$ to
$f/J = \fTrivFidOverJ$ ($f/G = \fTrivFidOverG$), sits the same distance
into the disordered phase. The fidelity susceptibility thus localizes
the bulk transition (through an order-parameter-free probe) a
comfortable distance above the operating field, placing the operating
point on the ordered side of the boundary it identifies. We now confirm
that placement directly with an order parameter, which both removes any
residual ambiguity in reading a phase off a response function and
resolves the open-boundary $\chiF$ peak discussed above.

\subsection{The squared \texorpdfstring{$\Z_3$}{Z3} clock order parameter}
\label{app:fs_order_parameter}

The fidelity susceptibility marks where the ground state turns
over, but as a response function it does not by itself certify
which phase a given field lies in: that is the job of an order
parameter. For the $\Z_3$ clock model this is the charge-conserving
squared clock magnetization $m_0^2$ introduced in
Eq.~\eqref{eq:m2_def} (Sec.~\ref{sec:ccm_order_parameter}), evaluated
here in the same $q = 0$ ground state used for $\chiF$. Its system-size
scaling is the phase diagnostic: in the ordered phase the connected
correlations $\langle Z_i^\dagger Z_j\rangle$ approach a nonzero
constant at large $|i-j|$, so $m_0^2$ plateaus
at an $L$-independent value (long-range order); in the disordered phase
the correlations decay over a finite correlation length $\ell$,
the double sum is $O(L\ell)$, and $m_0^2 \sim \ell/L \to 0$;
at criticality $m_0^2$ falls with
$L$ as a power law set by the anomalous dimension.

\begin{figure}[tb]
\centering
\includegraphics[width=\columnwidth]{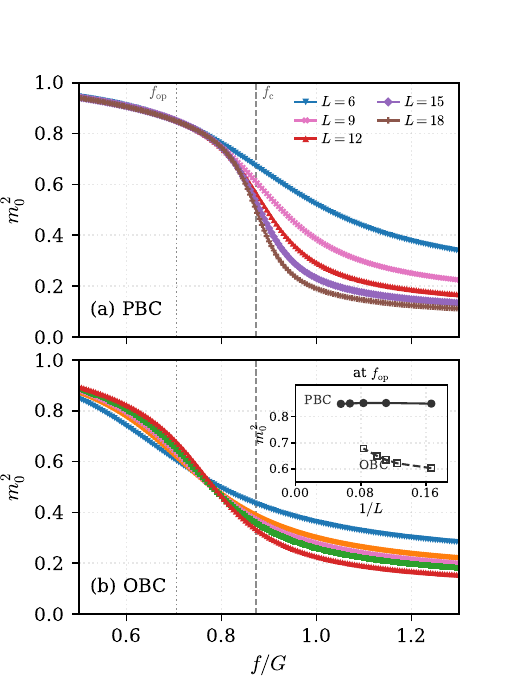}
\caption{%
Squared $\Z_3$ clock order parameter $m_0^2 = \langle M^\dagger
M\rangle/L^2$, $M = \sum_j Z_j$ [Eq.~\eqref{eq:m2_def}], versus $f/G$ at
the operating angle $\phi = \phival^\circ$, in the $q = 0$ ground state,
for $L = \LminFid$--$\LmaxPbcFid$ (panel~(a), periodic) and
$\LminFid$--$\LmaxFid$ (panel~(b), open boundaries). In both panels $m_0^2$ holds a
low-$f/G$ plateau (long-range $\Z_3$ order, with the operating-field value
$L$-independent under PBC at $m_0^2 = \mTwoOpPbcLmax$), falls near the critical field,
and splays toward zero as $1/L$ in the disordered tail. Vertical guides mark
the operating field ($f/G = \fOverGval$, dotted, $f_{\rm op}$), the
periodic critical field ($f/G = \fcFidOverG$, dashed, $f_{\rm c}$), and
a deep-disordered reference ($f/G = \fDeepTrivOverG$, dash-dotted).
Inset (panel~b): $m_0^2$ at the operating
field versus $1/L$, periodic (filled circles, flat on the plateau) and
open (open squares, rising toward the same plateau as the open-end
disordered fraction heals). The operating point is ordered under both
boundary conditions.}
\label{fig:fidelity_order_parameter}
\end{figure}

Figure~\ref{fig:fidelity_order_parameter} shows $m_0^2$ versus $f/G$ for
periodic ($L = \LminFid$--$\LmaxPbcFid$) and open ($L = \LminFid$--$\LmaxFid$)
boundaries. The
three regimes are plainly resolved. At low $f/G$ the periodic curves
pile onto a common, $L$-independent plateau (long-range $\Z_3$
order); near the critical guide they fall and cross; and in the
disordered tail they splay apart and descend toward zero as $1/L$. At
the operating field the periodic order parameter is squarely on the
ordered plateau, $m_0^2 = \mTwoOpPbcLmaxPbc$ at $L = \LmaxPbcFid$ and already
$m_0^2 = \mTwoOpPbcLmin$ at $L = \LminFid$ (flat to two decimals across the
whole range $L = \LminFid$--$\LmaxPbcFid$, i.e., no decay with system
size), more than four-fifths of the fully polarized ceiling $m_0^2 = 1$. The open chain shows the same behavior
once its boundary is accounted for: the inset of
Fig.~\ref{fig:fidelity_order_parameter} plots $m_0^2$ at the operating
field against $1/L$, and the open-boundary values rise with
$L$ (from $m_0^2 = \mTwoOpObcLmin$ at $L = \LminFid$ to
$m_0^2 = \mTwoOpObcLmax$ at $L = \LmaxFid$), climbing toward the periodic
plateau as the fixed disordered fraction carried by the two open ends
heals away. An ordered bulk with disordered edges produces exactly this
finite, boundary-dependent offset that closes as $1/L$; a disordered bulk
would instead drive $m_0^2 \to 0$ under both boundary conditions. The
order parameter therefore places the operating point firmly in the
ordered phase under both boundary conditions, and in particular
the leftward-shifted open-boundary $\chiF$ peak of
Fig.~\ref{fig:fidelity_susceptibility}(b) reflects the boundary-depressed
gap, not a bulk that has left the ordered phase;
Sec.~\ref{app:fs_finite_open_boundary} makes this quantitative, showing
that this peak, the $m_0^2$ crossing, and a Binder cumulant all heal upward
with $L$ toward the same bulk $\fc$.

Taken together, the periodic $\chiF$ collapse fixes the bulk critical
ratio $\fc/G = \fcFidOverG$, and the order parameter certifies that the
operating point at $f/G = \fOverGval$ sits well below it, deep in the
ordered phase. The direct demonstration
that this ordered phase is the topological one (that an open chain at
the experimentally accessible sizes carries the parafermion edge modes,
with the $\Z_3$ triplet collapsing exponentially onto the
ground state) is given in Sec.~\ref{sec:ccm_parafermions}
(Fig.~\ref{fig:ccm_spectrum}) and the edge-gap inset of
Fig.~\ref{fig:microscopic_spectrum}. The
topological claim thus rests on the bulk order parameter and the
edge-mode gap, not on the open-boundary $\chiF$ peak.

\subsection{The finite-open-boundary determination}
\label{app:fs_finite_open_boundary}

Sections~\ref{app:fs_results} and~\ref{app:fs_order_parameter} each produced
an open-boundary feature that sits below the bulk critical field at
finite size: the displaced $\chiF$ peak
[Fig.~\ref{fig:fidelity_susceptibility}(b)] and the open $m_0^2$ curve crossing
[Fig.~\ref{fig:fidelity_order_parameter}(b)]. These are not rival critical
fields but two finite-size, boundary-shifted estimators of the single
bulk transition: with open ends a finite fraction of the chain lies in an edge
region, depressing both the gap minimum (which shifts the $\chiF$ peak down)
and the local order (which shifts the $m_0^2$ crossing down), and both shifts
heal as $1/L$. The two probes are unequally exposed to the edge, however: because
$\chiF$ weights excitations by the inverse-square gap
[Eq.~\eqref{eq:chiF_spectral}], it is dominated by the softest mode, which under
open boundaries is a boundary excitation, so its peak tracks the edge-depressed
gap minimum, which sits well below $\fc$, rather than the bulk transition. The
order parameter is instead a bulk spatial average that weights the two open ends
at only $O(1/L)$ (the leading correction canceling in the Binder ratio),
and so stays bulk-faithful. This is why the $\chiF$ peak is the most
boundary-shifted of the three estimators and the Binder crossing the least.
Concretely, the successive-size open $m_0^2$ crossings climb from
$f/G = \fcObcMtwoCrossSmall$ to $\fcObcMtwoCrossLarge$, and the open $\chiF$
peaks from $\fcObcChiFPeakSmall$ to $\fcObcChiFPeakLarge$, as the chain is
lengthened from $L = \LminFid$ to $\LmaxFid$. Both estimators heal upward
toward the bulk ratio $\fc/G = \fcFidOverG$ fixed by the periodic collapse
[Eq.~\eqref{eq:collapse_result}]; we now add a sharper, standard
locator (the Binder cumulant) and read all three against $1/L$.

The Binder ratio of clock-magnetization moments,
\begin{equation}
  g(L, f) = \frac{\langle |M|^4\rangle}{\langle |M|^2\rangle^2},
  \qquad |M|^2 = M^\dagger M,
  \label{eq:binder_def}
\end{equation}
is evaluated in the same $q = 0$ ground state used throughout, with
$\langle |M|^4\rangle = \langle (M^\dagger M)^2\rangle$ ($M^\dagger M$
Hermitian). It runs between
two limits: $g \to 1$ deep in the ordered phase, where $|M|^2$ has vanishing
relative fluctuations, and $g \to 2$ in the disordered phase, the value for a
zero-mean two-component (complex) order parameter; the normalized cumulant is
$U = 2 - g$. The $L$-crossing of $g$ locates the transition and is independent
of this normalization: any affine $U = a - b\,g$ crosses where
$g(L_1, f) = g(L_2, f)$, so only the crossing's height, not its field, depends
on the convention. Because $g$ is a ratio of two moments of the same scaling
dimension, the leading size dependence cancels and only a subleading
correction-to-scaling survives; the raw $m_0^2$ crossing, by contrast, still
carries the uncanceled order-parameter prefactor and so drifts more. The open
Binder crossing indeed drifts about $\binderDriftPct\,\%$ less than the $m_0^2$
crossing (slopes $\binderObcSlope$ versus $\mTwoObcSlope$ in $1/L$), and sits
closer to the bulk field at every size.

\begin{figure}[tb]
\centering
\includegraphics[width=\columnwidth]{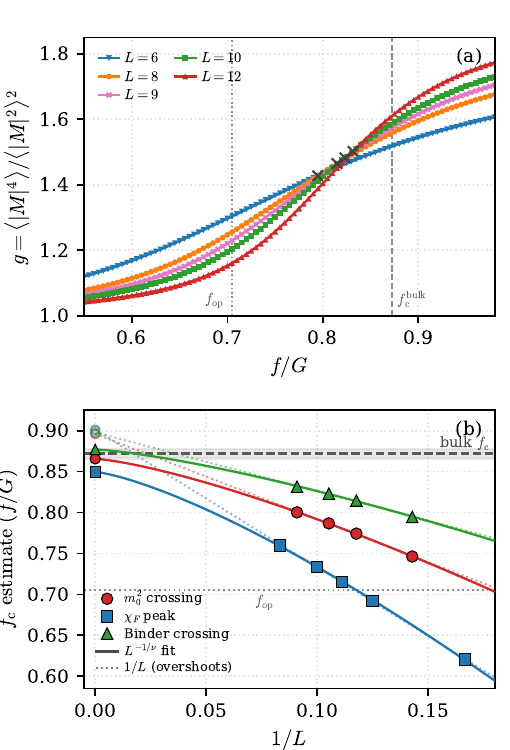}
\caption{%
Finite-open-boundary determination of the critical field at the operating angle
$\phi = \phival^\circ$. (a)~The open-boundary Binder ratio
$g = \langle|M|^4\rangle/\langle|M|^2\rangle^2$ [Eq.~\eqref{eq:binder_def}] for
$L = \LminFid$--$\LmaxFid$, running between the ordered ($g = 1$) and disordered
($g = 2$) limits and crossing sharply near the transition (crosses).
(b)~The three open-boundary estimators, the $m_0^2$ curve crossing (circles), the
$\chiF$ peak (squares), and the Binder crossing (triangles), versus $1/L$
(pairwise crossings at the effective size $L_{\rm eff} = (L_a + L_b)/2$). Each is
extrapolated two ways: with the correct finite-size-scaling exponent $L^{-1/\nu}$ (solid, filled
intercept), which brackets the bulk $\fc/G = \fcFidOverG$ (band) from below
($m_0^2$) and above (Binder), and with a model-free $1/L$ fit (dotted, open
intercept), which overshoots. All heal upward with $L$; the Binder
crossing drifts least, and its edge-free periodic twin (not shown) extrapolates
to only $\fcPbcBinderGap$ above the bulk collapse, a finite-size estimator
spread, not a boundary effect. The operating field $f/G = \fOverGval$
(lower dotted line) lies below the whole trajectory.}
\label{fig:obc_boundary}
\end{figure}

Figure~\ref{fig:obc_boundary} collects the three open-boundary estimators
against $1/L$. The Binder crossings climb from $f/G = \fcObcBinderCrossSmall$
to $\fcObcBinderCrossLarge$, lying above the $m_0^2$ crossings at every size. The
finite-size shift of a pseudo-critical field scales not as $1/L$ but as
$L^{-1/\nu}$; fitting that exponent, with $\nu = \nuFid$ imported from the
periodic collapse [Eq.~\eqref{eq:collapse_result}], the open $m_0^2$ and Binder
crossings extrapolate to $f/G = \fcObcMtwoExtrap$ and $\fcObcBinderExtrap$,
bracketing the bulk critical field $\fc/G = \fcFidOverG$ from below and
above. Only the universal exponent, not the bulk field, is imported, so the
crossings remain an independent measurement. The small spread between them is a
finite-size systematic of the sizes within reach, not a boundary artifact: these
charge-sector crossings extend only to $L = \LmaxFid$, whereas the periodic
collapse reaches $L = \LmaxPbcFid$ and is the better-converged estimate. That the
Binder overshoot is not edge-induced is confirmed by its periodic twin (the
same cumulant analysis on periodic chains, free of any boundary), which
extrapolates to $f/G = \fcPbcBinderExtrap$, only $\fcPbcBinderGap$ above the
collapse and comparable to the intercept's own extrapolation uncertainty
($\fcObcBinderSigma$, the shift on dropping the smallest pair); the estimators
thus agree within their finite-size error. A model-free $1/L$ fit instead
overshoots badly (the Binder intercept rises to $\fcObcBinderExtrapLin$) because
$1/L$ decays more slowly than the true $L^{-1/\nu}$ (the exponent $1/\nu$ exceeds
unity); the most boundary-shifted $\chiF$ peak, poorly captured by a single
power, sits farthest below at $\fcObcChiFExtrap$.

Against this, the operating field $f/G = \fOverGval$ lies well below the entire
trajectory: below every $m_0^2$ and Binder crossing, below all three extrapolated
destinations, and below the bulk $\fc/G = \fcFidOverG$, with only the two
smallest $\chiF$ peaks (the most boundary-shifted estimator, reaching down to
$\fcObcChiFPeakSmall$ at $L = \LminFid$) dipping below it. The
operating point is therefore deep on the ordered side of the finite open chain,
consistent with the periodic determination and with the order parameter of
Sec.~\ref{app:fs_order_parameter}.

\begin{figure}[tb]
\centering
\includegraphics[width=\columnwidth]{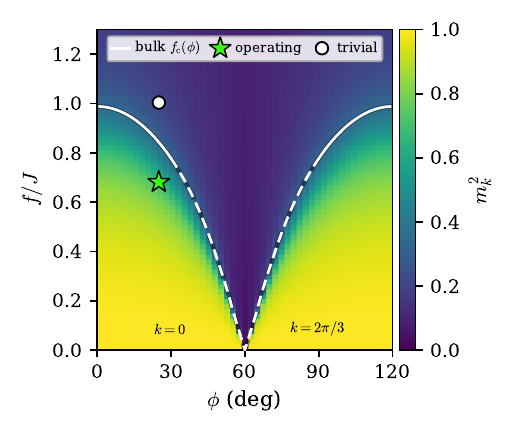}
\caption{%
Squared $\Z_3$ clock structure factor $m_k^2$ [Eq.~\eqref{eq:mk_def}] at the
commensurate wavevector of
each wedge (uniform $k = 0$ [the $m_0^2$ of Eq.~\eqref{eq:m2_def}] for
$\phi \le 60^\circ$, period-three $k = 2\pi/3$ for $\phi \ge 60^\circ$) on
the open chain ($L = \obcMapL$, linear color scale) over the $(\phi, f/J)$
plane, the open-chain companion to the main-text periodic order-parameter map
of Fig.~\ref{fig:m2_phase_diagram}, on the same window as the $\chiF$ map of
Fig.~\ref{fig:fidelity_phase_diagram}. The right wedge is
rendered from the computed half-domain $\phi \in (0, 60^\circ]$ through the
exact gauge identity $m_{2\pi/3}^2(120^\circ - \phi) = m_0^2(\phi)$ (see text);
the uniform $m_0^2$ itself does not reflect. Bright (large $m_k^2$) is the ordered phase,
dark (small $m_k^2$) the disordered phase; the white curve is the periodic
critical locus $\fc(\phi)$ carried over from
Fig.~\ref{fig:fidelity_phase_diagram}, solid and dashed as there (dashed:
finite-size crossover estimate; an incommensurate phase intervenes near
$\phi = 60^\circ$ in the thermodynamic limit). The open contour is itself
boundary-shifted and is not used to define the boundary. The green star is the
operating point ($\phi = \phival^\circ$, $f/J = \fOpFidOverJ$), inside the
ordered region under open boundaries; the white circle is the equidistant
trivial reference ($f/J = \fTrivFidOverJ$), reflected through the bulk $\fc$
into the disordered region.}
\label{fig:obc_phase_diagram}
\end{figure}

The same diagnostic, adapted to the commensurate pattern of each wedge,
resolves the phase angle by angle.
Figure~\ref{fig:obc_phase_diagram} maps the squared clock structure factor
$m_k^2$ of Eq.~\eqref{eq:mk_def} on
the open chain (at $L = \obcMapL$, matching the periodic maps) across the same
$(\phi, f/J)$ window, the open-chain companion of the main-text
order-parameter map of Fig.~\ref{fig:m2_phase_diagram}, with which it shares
the observable and the rendering conventions, so the two are directly
comparable. The
wavevector is fixed by the wedge: the uniform component $k = 0$ (the $m_0^2$
of Eq.~\eqref{eq:m2_def}) for $\phi \le 60^\circ$, and the period-three
component $k = 2\pi/3$ for $\phi \ge 60^\circ$, where the low-field order is
$\langle Z_j \rangle \propto \om^{j}$ and the uniform $M$ vanishes
identically (for $L$ divisible by three). The two wedges are exact images of
one another: the site-dependent clock rotation $Z_j \to \om^{j} Z_j$, combined
with the $Z \to Z^\dagger$ charge conjugation (the model's
complex-conjugation symmetry), maps $H(\phi)$ onto $H(120^\circ - \phi)$
while interchanging the
$k = 0$ and $k = 2\pi/3$ components, so the right wedge is rendered from the
computed half-domain $\phi \in (0, 60^\circ]$ through the identity
$m_{2\pi/3}^2(120^\circ - \phi) = m_0^2(\phi)$. The spectrum and $\chiF$ are
invariant under this mapping, but the uniform $m_0^2$ is not: it is the
order parameter only on the fundamental wedge. A bright ordered region of
large $m_k^2$ fills the low-field wedge around each achiral point and fades to
small values above. Unlike $\chiF$,
which ridges sharply at the transition, $m_k^2$ crosses over smoothly and its
finite-size open contour is itself boundary-shifted; we therefore overlay the
periodic critical locus $\fc(\phi)$ from
Fig.~\ref{fig:fidelity_phase_diagram} as a guide rather than reading a boundary
off the open map. The operating point ($\phi = \phival^\circ$,
$f/J = \fOpFidOverJ$, star) sits well inside the ordered region and below the
bulk locus at its angle (ordered on the open chain too), the angle-resolved
counterpart of the per-size $m_0^2$ rise of Sec.~\ref{app:fs_order_parameter};
the equidistant trivial reference (white circle, $f/J = \fTrivFidOverJ$),
reflected through the bulk $\fc$, sits the same distance above the locus in the
disordered region, confirming the placement is symmetric about the boundary.

\section{Operating-point optimization}
\label{app:operating_point}

This appendix details the multi-objective optimization that fixes the
operating point of Sec.~\ref{sec:operating_point}
(Table~\ref{tab:operating_point}). It is a one-time design calculation
whose outcome is fixed thereafter; every subsequent result in this paper
evaluates the model at these parameters.

\subsection{Decision vector and constraints}

The search ranges over the ten microscopic design parameters of a bond,
\begin{equation}
  \mathbf{p} = (a,\, R,\, \alpha,\, \Dtri,\,
                x_A, y_A, \Delta_A,\, x_B, y_B, \Delta_B),
  \label{eq:decision_vector}
\end{equation}
with the global Rabi frequency $\Omega$ held fixed. Each evaluation of
$\mathbf{p}$ reconstructs the single-cell quantities
$\Utri = \Cvi / a^6$ and the perturbative transverse field
$f = (\Omega^2/4)\,(\Dtri^{-1} + (\Utri - \Dtri)^{-1})$
(Sec.~\ref{sec:cell_encoding}), then builds the bond and ancilla geometry
and evaluates the total bond Fourier coefficients $h_{pq}^{\rm tot}$ of
Sec.~\ref{sec:total_bond_interaction}, from which
$J = |h_{12}^{\rm tot}|$, $\phi = \arg h_{12}^{\rm tot} - \pi$, and
$G = J\,|\sin 3\phi|$ follow.

The admissible region is set by the QuEra Aquila envelope of
Table~\ref{tab:constraints} and by the internal consistency of the
effective description:
\begin{enumerate}
  \item all interatomic distances obey the minimum-spacing bound
    $d_{\min} \ge \minSpacingVal\um$ of Table~\ref{tab:constraints};
  \item the chiral gap scale $G$ is kept sizable, preserving a usable
    energy budget for the ordered phase (the operating point attains
    $G \simeq \Gval\kHz$);
  \item the control ratio is held in the ordered regime by a one-sided
    constraint, $f/G$ capped at approximately $0.70$ during the search;
    the grid-rounded optimum realizes $f/G \simeq \fOverGval$
    (Sec.~\ref{sec:operating_point});
  \item the Born--Oppenheimer treatment of the ancillas
    (Sec.~\ref{sec:ancilla_construction}) is kept valid by a wide
    timescale separation $\Omega \gg J$, i.e., an upper bound on $J$;
  \item the single-cell protection gap
    $\Gamma_{\rm cell} = \min(\Dtri,\, \Utri - \Dtri)$ of
    Sec.~\ref{sec:operating_point} is kept large, enforced through the
    search range of $\Dtri$ rather than through a penalty (the
    operating point attains $\Gamma_{\rm cell} \simeq \GammaCellVal\MHz$);
  \item every programmed per-atom detuning $\Dtri + \delta\Delta_m$
    (Table~\ref{tab:operating_point}), together with the one-signed
    local-detuning mask depth required to reach down to the resonant
    ancillas, fits within the platform detuning ranges of
    Table~\ref{tab:constraints} (a bound on the assembled per-atom
    detunings, not merely on the search variable $\Dtri$; it is
    verified at the converged, grid-rounded optimum rather than
    imposed during the search).
\end{enumerate}

\subsection{Objective}

The quantity actually minimized is the cross-talk-aware two-body residual
introduced in Sec.~\ref{sec:edge_mode_scaling},
\begin{equation}
  r(\mathbf{p}) =
    \frac{|h_{11}^{\rm tot}|}{|h_{12}^{\rm tot}|}
    \bigg|_{\text{chain interior bond}},
  \label{eq:objective_ratio}
\end{equation}
evaluated for the central bond of an $L = 4$ chain, the
shortest chain in which a bond is flanked by neighbors on both sides, so
that its Born--Oppenheimer energy table carries the full inter-bond
cross-talk. The first four constraints above are imposed as hinge penalties:
the optimizer minimizes
\begin{equation}
  r(\mathbf{p}) + \lambda \sum_c \max\!\left(0,\, g_c(\mathbf{p})\right),
  \label{eq:scalarized_objective}
\end{equation}
We use $\lambda=8$, with the dimensionless constraint violations
\begin{equation}
\begin{aligned}
g_1 &= f/G-0.70, &
g_2 &= \frac{27\,\mathrm{kHz}-G}{20\,\mathrm{kHz}},\\
g_3 &= \frac{4\,\mu\mathrm{m}-d_{\min}}{1\,\mu\mathrm{m}}, &
g_4 &= \frac{J-\Omega/20}{20\,\mathrm{kHz}}.
\end{aligned}
\end{equation}
Here $J$ and $G$ are evaluated for the central bond of the $L=4$ chain. The penalties suppress violations during the search, while hardware feasibility is checked separately for the final rounded design using the assembled per-atom detunings.
Minimizing the chain residual~\eqref{eq:objective_ratio} rather than its
isolated-bond counterpart is the essential choice: as
Sec.~\ref{sec:edge_mode_scaling} shows, it is what restores the
exponential edge-mode collapse in the extended array.

\subsection{Local search in the cancellation basin}

Driving the complex coefficient $h_{11}^{\rm tot}$ toward zero imposes
two real conditions, $\mathrm{Re}\,h_{11}^{\rm tot} = \mathrm{Im}\,
h_{11}^{\rm tot} = 0$, so the cancellation locus is a codimension-two
surface in the ten-dimensional parameter space.

A global search from scratch rarely locates such a narrow basin. We
therefore seed the optimization at the isolated-bond design, which
already lies in the isolated-bond cancellation basin, and refine locally
with a derivative-free Powell search; the refinement slides along this
surface until the chain residual~\eqref{eq:objective_ratio}, not
merely the isolated-bond one, is minimized, while the penalty terms hold
the trajectory inside the admissible region. We initialize the optimization at the isolated-bond design and refine locally using the derivative-free Powell method, with $\texttt{xtol}=10^{-5}$, $\texttt{ftol}=10^{-6}$, and a maximum of 4000 iterations. The global drive remains fixed at $\Omega=1.18\,\mathrm{MHz}$. The resulting design variables are rounded to $0.05\,\mu\mathrm{m}$ for $a,R,x_A,y_A,x_B,y_B$, $0.01\,\mathrm{MHz}$ for the detunings, and $0.1^\circ$ for $\alpha$, following the nominal control precisions of Sec. III A. The cancellation basin contains several nearby designs with comparable residuals; Table II specifies the selected rounded design. Its cell detuning is subsequently adjusted to $19.50\,\mathrm{MHz}$ to satisfy the global-detuning and local-mask bounds after including the symmetry-restoring offsets.

\begin{table}[tb]
\centering
\caption{%
Per-cell chain-recalibrated detuning offsets
$\delta\Delta_m^{(j)}$ in kHz for $L=2,\ldots,6$.
Cells are numbered consecutively along the chain, and
$m=0,1,2$ labels the clock-state vertices.
Entries are rounded to the nearest kHz; the calculations
use unrounded offsets, whose sum vanishes within each cell.}
\label{tab:chain_detuning_offsets}
\begin{ruledtabular}
\begin{tabular}{ccrrr}
$L$ & $j$
& $\delta\Delta_0^{(j)},\, \kHz$
& $\delta\Delta_1^{(j)},\, \kHz$
& $\delta\Delta_2^{(j)},\, \kHz$ \\
\colrule
2 & 1 & $23$   & $-234$ & $211$  \\
  & 2 & $-123$ & $343$  & $-220$ \\
\colrule
3 & 1 & $23$   & $-233$ & $210$  \\
  & 2 & $-98$  & $108$  & $-9$   \\
  & 3 & $-123$ & $343$  & $-220$ \\
\colrule
4 & 1 & $23$   & $-234$ & $210$  \\
  & 2 & $-98$  & $108$  & $-10$  \\
  & 3 & $-98$  & $107$  & $-9$   \\
  & 4 & $-123$ & $343$  & $-220$ \\
\colrule
5 & 1 & $23$   & $-234$ & $210$  \\
  & 2 & $-98$  & $108$  & $-10$  \\
  & 3 & $-98$  & $108$  & $-10$  \\
  & 4 & $-98$  & $107$  & $-9$   \\
  & 5 & $-123$ & $343$  & $-220$ \\
\colrule
6 & 1 & $23$   & $-234$ & $210$  \\
  & 2 & $-98$  & $108$  & $-10$  \\
  & 3 & $-98$  & $108$  & $-10$  \\
  & 4 & $-98$  & $108$  & $-10$  \\
  & 5 & $-98$  & $107$  & $-9$   \\
  & 6 & $-123$ & $343$  & $-220$ \\
\end{tabular}
\end{ruledtabular}
\end{table}

\subsection{Per-cell detuning offsets}
\label{app:per_cell_detunings}

Table~\ref{tab:chain_detuning_offsets} lists the per-cell detuning offsets used for the corrected microscopic spectra of Sec.~\ref{sec:edge_mode_scaling}, evaluated at the operating point of Table~\ref{tab:operating_point}. For each chain length, the offsets are obtained from the partial means of the full-chain Born--Oppenheimer energy in Eq.~\eqref{eq:chain_mitigation}, including the joint response of all ancillas and all direct interactions between cells. They cancel the one-body symmetry-breaking contribution at each cell's position. The atom at vertex $m$ of cell $j$ has detuning
\[
  \Delta_{j,m} = \Dtri + \delta\Delta_m^{(j)},
  \qquad
  \sum_{m=0}^{2}\delta\Delta_m^{(j)} = 0,
\]
where the zero-mean condition holds before display rounding.

For $L=2$, the two triples reduce to the isolated-bond offsets. The universal first, bulk, and last triples of Table~\ref{tab:operating_point} are obtained from cells $j=1,3,5$ of the $L=5$ calibration, respectively.

\FloatBarrier
\section{Preparation protocols and numerical diagnostics}
\label{app:quench_diagnostics}

\subsection{Targets, offsets, and measurement convention}

The $L=2,3$ calculations below use the full $2^{5L-2}$-dimensional
microscopic Hilbert space, with no blockade truncation. The triangle
vertices are numbered counterclockwise, with vertex $0$ at angle
$\alpha=\alphaval^\circ$ relative to the positive chain axis.
The operating detunings are
$\Delta_{j,m}^{\rm op}=\Dtri+\delta\Delta_{j,m}$ on cells and zero on ancillas.
For each $L$, the unrounded offsets $\delta\Delta_{j,m}$ are obtained from the
joint-ancilla BO energy table as in
Appendix~\ref{app:per_cell_detunings}; the rounded table entries are not
used as numerical input.

The product-preparation target is
$\ket{\Psi_{\boldsymbol{s}}^{\rm BO}}
=\ket{\boldsymbol{s}}\ket{\chi_{\boldsymbol{s}}}$, where
$\ket{\chi_{\boldsymbol{s}}}$ is the joint ancilla ground state with
the clocks frozen in configuration $\boldsymbol{s}$.
All quench benchmarks use $\boldsymbol{s}=(0,\ldots,0)$.

Let $V$ embed the clock and ancilla Hilbert spaces into the microscopic
Hilbert space by mapping each clock state to the corresponding
single excitation in its cell and leaving the ancilla occupations
unchanged. The projector onto this logical subspace is
$P_{\rm log}=VV^\dagger$. For a clock observable $O$, the microscopic
measurement operator is
\begin{equation}
O_{\rm micro}
=V(O\otimes I_{\rm anc})V^\dagger.
\label{eq:prep_observable_extension}
\end{equation}
We use Eq.~\eqref{eq:prep_observable_extension} for both $m_0^2$ and the
complex bond correlators. Both are diagonal in the occupation basis,
and their expectation values can evolve under $H_{\rm op}$. We average
over all shots, assigning zero to outcomes with any invalid cell.
Postselecting valid outcomes would instead give
$\langle O_{\rm micro}\rangle/w_{\rm log}$, where
$w_{\rm log}=\langle P_{\rm log}\rangle$ is the probability that every
cell contains exactly one excitation.

\begin{figure}[!t]
\centering
\includegraphics[width=\columnwidth]{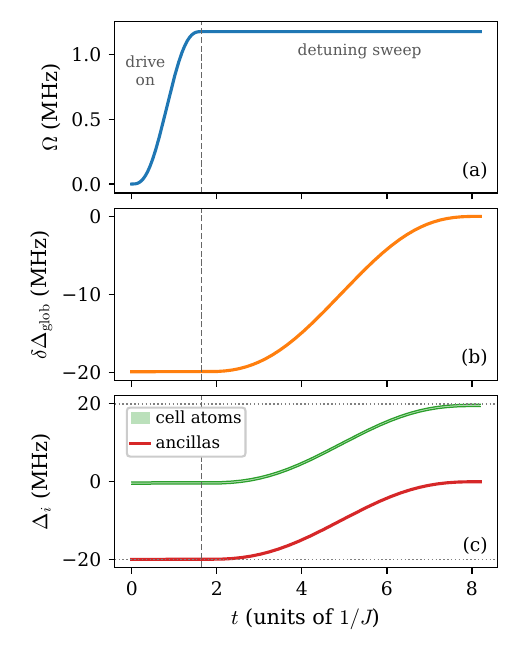}
\caption{%
Time-dependence of the microscopic parameters in the ground-state-manifold-preparation protocol of Eqs.~\eqref{eq:frequency-ramp} and
\eqref{eq:detuning-ramp-2}. (a)~Rabi amplitude $\Omega(t)$.
(b)~Common detuning offset $\delta\Delta_{\rm glob}(t)$.
(c)~Resulting detunings $\Delta_i(t)$ of the cell atoms (range at $L=3$) and of the
ancillas; dotted lines mark the $\pm\gsRealDmax\MHz$ envelope.
The dashed line separates the two stages.}
\label{fig:sec7_protocol}
\end{figure}

\subsection{Ground-state-manifold-preparation protocol}

For the adiabatic ground-state-manifold preparation, set the maximal detuning $D=\gsRealDmax\MHz$, the first-step duration $T_{\rm on}=\gsRealTon\us$, and the second-step duration 
$T_{\rm sweep}=\gsRealTsweep\us$, and the global preparation time
$T_{\rm f}=T_{\rm on}+T_{\rm sweep}$. Both stages use the smooth interpolation profile
\begin{equation}
s(u)=10u^3-15u^4+6u^5,\qquad 0\le u\le1.
\label{eq:prep_smoothstep}
\end{equation}
The first and second derivatives vanish at both endpoints.
The Rabi amplitude is controlled according to
\begin{equation}
\Omega(t)=
\begin{cases}
\Omega_{\rm op}s(t/T_{\rm on}),&0\le t<T_{\rm on},\\
\Omega_{\rm op},&T_{\rm on}\le t\le T_{\rm f},
\end{cases}
\label{eq:frequency-ramp}
\end{equation}
and
\begin{equation}
\delta\Delta_{\rm glob}(t)=
\begin{cases}
-D,&0\le t<T_{\rm on},\\
-D\left[1-s\left(\dfrac{t-T_{\rm on}}{T_{\rm sweep}}\right)\right],
&T_{\rm on}\le t\le T_{\rm f}.
\end{cases}
\label{eq:detuning-ramp-2}
\end{equation}
Every atom has $\Delta_i(t)=\Delta_i^{\rm op}+\delta\Delta_{\rm glob}(t)$.
In the subtractive-mask convention, the physical global channel is
\begin{equation}
\Delta_{\rm glob}(t)=\max_i\Delta_i^{\rm op}+\delta\Delta_{\rm glob}(t).
\label{eq:prep_hardware_detuning}
\end{equation}
Thus, $\delta\Delta_{\rm glob}=0$ corresponds to the operating point. At $L=2$, the global channel runs from approximately $-0.0572\MHz$ to $19.8428\MHz$, while the ancillas run from $-D$ to zero. The per-atom detunings remain within the experimentally accessible interval $[-D, +D]$
(Fig.~\ref{fig:sec7_protocol}).

\subsection{Clock-product-state-preparation protocol}

The clock-product-state-preparation protocol starts from the all-atoms-ground vacuum, with
$\Omega=\Omega_{\rm op}$ throughout the subsequent evolution. At the end of the protocol, it prepares the system in the clock product state $\bigotimes_{j=1}^L\ket{k_j}$, where $k_j = 0,1,2 $. For concreteness, we choose the clock state in each cell to be zero, $k_j = 0$.

The protocol consists of three steps. During the \emph{loading} step, the target vertices $(j, k_j =0)$ are placed at the resonance $\Delta^{\text{load}}_{j,0}=0$, while every other cell atom has the largest negative detuning possible, $\Delta^{\text{load}}_{j,1}=\Delta^{\text{load}}_{j,2}=-D$. We apply a global $\pi$-pulse, by acting with the constant Hamiltonian for $T_{\rm load}=1/(2\Omega_{\rm op})= \qTauPi\us$, and loading the target vertices to the excited state. At the beginning of the \emph{dress} step, $T_{\rm dress} = \qTdressStar\us$ the detunings of the target Rydberg atoms then jump to $\Delta^{\rm dress}_{j, 0}=D$, the other cell vertices
remain detuned at $\Delta^{\rm dress}_{j,1} =\Delta^{\rm dress}_{j,2} = -D$. On the other hand, the ancillas are slowly ramped to resonance. During the \emph{release} step,
$T_{\rm rel}=\qTrel\us$, each cell detuning is ramped to its operating value. The ancilla Rydberg atoms remain at zero detuning. 

Let $t_0=T_{\rm load}+T_{\rm dress}$ be the start of the release stage and
$T_{\rm tot}=t_0+T_{\rm rel}$ the total preparation time.
During release, $u=(t-t_0)/T_{\rm rel}$ runs from zero to one.
The time profile of the ancilla detunings is
\begin{widetext}
\begin{equation}
\Delta_a(t)=\begin{cases}
-D, & 0\le t<T_{\rm load},\\
-D\left[1-s\left(\dfrac{t-T_{\rm load}}{T_{\rm dress}}\right)\right],
  & T_{\rm load}\le t<t_0,\\
0, & t_0\le t\le T_{\rm tot}.
\end{cases}
\label{eq:detuning-ramp}
\end{equation}
The corresponding time dependence of the local detunings for atoms at the $m$th vertex of the $j$th cell is then given by
\begin{equation}
\Delta_{j,m}(t)=
\begin{cases}
\Delta_{j,m}^{\rm load}, & 0\le t<T_{\rm load},\\
\Delta_{j,m}^{\rm dress}, & T_{\rm load}\le t<t_0,\\
(1-u)\Delta_{j,m}^{\rm dress}+u\Delta_{j,m}^{\rm op},
  & t_0\le t\le T_{\rm tot},
\end{cases}
\end{equation}
where the \emph{dress} and \emph{load} local detunings of a given atom depend on whether it is target or not, $\Delta_{j,0}^{\rm load}=0$, $\Delta_{j,0}^{\rm dress}=D$, and
$\Delta_{j,m}^{\rm load}=\Delta_{j,m}^{\rm dress}=-D$ for $m=1,2$.
\end{widetext}